\documentclass[preprint,review,12pt]{elsarticle}
\biboptions{numbers,super,sort&compress}
\usepackage[a4paper,margin=1in]{geometry}
\usepackage{float}

\makeatletter
\usepackage{xcolor}

\def\ps@pprintTitle{%
\let\@oddhead\@empty
\let\@evenhead\@empty
\def\@oddfoot{}%
\let\@evenfoot\@oddfoot}
\makeatother
\usepackage{graphicx, subcaption}
\usepackage{lineno}
\usepackage{epstopdf}
\usepackage{color}
\usepackage{multirow}
\usepackage{textcomp,gensymb}
\usepackage{lineno}
\usepackage{xcolor}
\usepackage{physics}
\usepackage{epsfig}
\usepackage{amsmath}
\usepackage{amssymb}
\usepackage{booktabs}
\usepackage{siunitx}
\usepackage{breqn}
\biboptions{numbers,super,sort&compress}
\usepackage[hidelinks]{hyperref}
\makeatletter
\renewcommand{\@biblabel}[1]{#1.}
\makeatother
\usepackage[capitalize]{cleveref}

\usepackage{credits}
\journal{}

    \usepackage{graphicx}
\usepackage{subcaption}

\usepackage{setspace}
\usepackage{etoolbox}

\abstracttitle{}


\renewcommand{\footnoterule}{%
    \kern-3pt
    \hrule width \textwidth height 0.4pt
    \kern 2.6pt
}

\makeatletter
\renewcommand{\@makefntext}[1]{%
    \noindent
    \textsuperscript{\@thefnmark}#1%
}
\makeatother

\usepackage{titlesec}
\titleformat{\subsection}
  {\normalfont\normalsize\bfseries}
  {}{0pt}{}

\titleformat{\subsubsection}
  {\normalfont\normalsize\bfseries}
  {}{0pt}{}

\begin{document}
\begin{frontmatter}

\title{Moisture-Driven Corrosion of Ni--Cr Alloys in MgCl$_2$--NaCl Molten Salts: A Coupled Reaction--Diffusion Phase-Field Study}

\author{Thompson O. Igunma\textsuperscript{1}}

\author{Soumya Bandyopadhyay\textsuperscript{1}}

\author{Avi Porter\textsuperscript{1}}

\author{Chaitanya V. Bhave\textsuperscript{2}}

\author{Yongfeng Zhang\textsuperscript{3}}

\author{Vishal Yadav\textsuperscript{1}}

\author{Michael R. Tonks\textsuperscript{1,*}}

\address[1]{}
\address[2]{}
\address[3]{}

\makeatletter
\global\let\elsaddress\@empty
\makeatother

\fntext[affiliations]{%
Department of Materials Science and Engineering,
University of Florida, Gainesville, FL 32611, USA.
\textsuperscript{2}Computational Mechanics and Materials Group,
Idaho National Laboratory, Idaho Falls, ID, USA.
\textsuperscript{3}Nuclear Engineering and Engineering Physics,
University of Wisconsin-Madison, USA.
\textsuperscript{*}e-mail:
\href{mailto:michael.tonks@ufl.edu}{michael.tonks@ufl.edu}.}

\begin{abstract}
\vspace{-0.5cm}
\begin{singlespace}
This work presents a coupled reaction-diffusion phase-field model of moisture-driven corrosion of Ni-Cr alloys in MgCl$_2$-NaCl molten salts, implemented in the MOOSE framework. The model couples moisture transport, MgCl$_2$ and NaCl hydrolysis to form HCl, and HCl-mediated Cr chlorination, allowing the salt impurity chemistry and alloy microstructure to co-evolve under closed-system conditions with a finite initial moisture inventory. Parametric 2D simulations show that varying the MgCl$_2$/NaCl ratio under fixed moisture and alloy conditions changes the final Cr mass loss by less than 0.2\%, showing that salt composition is not the dominant factor controlling corrosion. Instead, the final Cr mass loss and depletion depth both increase linearly with the initial moisture concentration, reflecting an impurity-limited corrosion mechanism. Increasing the alloy Cr content from 7 to 20 mol.\% raises the Cr mass-loss rate by roughly a factor of four while decreasing the relative depth of GB Cr depletion, and decreasing the average grain size from 15.5 to 5.5~$\mu$m similarly increases the mass-loss rate (from about 0.46 to 1.76~mg/cm$^2$/hr) while reducing the depletion depth, in both cases without substantially changing the total Cr mass loss. Together, these results show that the salt moisture inventory governs the total extent of corrosion, while alloy Cr content and grain boundary density govern the rate and spatial distribution of Cr depletion, providing a mechanistic basis for interpreting the roles of salt purity, alloy composition, and microstructure in impurity-driven corrosion of molten chloride systems.
\end{singlespace}
\end{abstract}

\end{frontmatter}

\section{Introduction}{\label{intro}}
Molten salt are being considered for use as coolants in several applications, including molten salt fission reactors, fusion reactors, and concentrated solar plants~\cite{zohuri2020heat, smith2022structure, roper2022molten}. Their high boiling temperatures, low vapor pressures, high volumetric heat capacities, and thermal stability enable operation at elevated temperatures and near atmospheric pressure, providing favorable conditions for efficient heat transfer and energy conversion~\cite{roper2022molten,sridharan2013corrosion,olson2009materials}.

Despite these favorable thermophysical characteristics, the long term deployment of molten salt coolant depends strongly on the ability of structural materials to withstand corrosion in chemically aggressive molten salt environments.  In molten halide salts, Cr is one of the most electrochemically active alloying elements and is preferentially oxidized~\cite{sridharan2013corrosion}. Unlike many high temperature gaseous environments, in which stable oxide films can protect against continued oxidation, protective oxides are often thermodynamically unstable in molten halide salts and may dissolve into the salt~\cite{zheng2018corrosion,bhave2023electrochemical}. Continued selective dissolution of Cr produces a Cr depleted region beneath the exposed surface and can promote localized intergranular attack and near surface void formation~\cite{olson2009materials,manly1957aircraft}.

Changes to the chemical conditions of salt caused by impurities strongly influence the corrosion behavior of structural alloys in molten salts. In an aggregation of various corrosion data, Raiman and Lee~\cite{raiman2018aggregation} found that salt purity had the strongest correlation with corrosion rates in molten chloride and fluoride salt systems. Specifically, Ouyang et al.~\cite{ouyang2013effect} exposed Ni based alloys to molten FLiNaK containing different moisture concentrations at 600 and 700~$^\circ$C and found that increasing moisture content resulted in greater alloy mass loss, intergranular corrosion, and pitting. In MgCl$_2$-containing chloride salts, Ding et al.~\cite{ding2019molten,ding2021progress} showed that moisture-derived species, including MgOHCl and HCl, increase salt corrosiveness, while Okonkwo et al.~\cite{okonkwo2024corrosion} demonstrated the importance of controlling moisture and other reactive impurities to mitigate alloy degradation. D'Souza et al.~\cite{d2021impurity} further showed the effect of salt purity by exposing HAYNES 230 to molten KCl-MgCl$_2$-NaCl under different impurity conditions. The alloy exhibited improved corrosion resistance in the lower impurity salt, whereas the higher impurity condition produced more severe corrosion, preferential Cr depletion, and outward Cr transport along grain boundaries (GBs). Mortazavi et al.~\cite{mortazavi2022high} also found that thermal dehydration and chemical purification of MgCl$_2$-KCl-NaCl reduced the corrosion of HAYNES 230 by removing moisture-derived and oxygen-containing impurities. These studies demonstrate that moisture impurities and their reaction products strongly influence Cr dissolution, GB attack, and the overall severity of molten-salt corrosion.

Although experimental studies have identified important mechanisms governing impurity-driven corrosion in molten chloride salts, the coupled chemical and transport processes underlying this behavior remain difficult to resolve experimentally. Mesoscale simulations using approaches such as the phase-field (PF) method provide a means of investigating these interacting processes in space and time. Bhave et al.~\cite{bhave2023electrochemical} developed an electrochemical PF model to describe selective Cr depletion along GBs in Ni-Cr alloys exposed to molten FLiBe in 1D, 2D, and 3D. They then used that model to investigate the impact of the microstructure of pure Ni coatings on the corrosion \cite{bhave_effect_2025}. Mills et al.~\cite{mills2025uncovering} used a 1D PF model to rationalize experimental observations of corrosion in a Ni-Cr alloy exposed to molten FLiNaK, while Hendrix et al.~\cite{hendrix2025understanding} applied a PF model to investigate the mechanisms underlying microstructural evolution in a Ni-Cr alloy exposed to molten KCl-MgCl$_2$. 

These studies demonstrate the capability of PF models to describe selective dissolution, species transport, and microstructural evolution during molten-salt corrosion. However, existing PF models have not explicitly coupled these processes to the evolving impurity chemistry of the molten salt. The feedback among moisture-driven reactions, reactive species transport, interfacial Cr dissolution, and alloy transport has not been incorporated within a single model framework. The mechanistic relationship between salt moisture, local reactive species concentrations, and the spatial and temporal evolution of alloy corrosion remains unresolved.

The present work applies a PF model to investigate moisture-driven Cr dissolution and corrosion of Ni-Cr alloys exposed to molten MgCl$_2$-NaCl. The model couples moisture transport, MgCl$_2$ hydrolysis, reactive species formation and transport, selective Cr dissolution, Cr transport within the alloy, and corrosion product evolution. This formulation allows the salt chemistry and alloy response to evolve simultaneously, such that moisture-derived reactions modify the local driving force for Cr dissolution while interfacial reactions alter the local species concentrations and transport fields. The model is used to determine how moisture concentration, salt composition, reaction kinetics, alloy Cr content, and microstructure influence the rate, depth, and morphology of corrosion. The resulting framework provides a mechanistic basis for interpreting experimental observations and identifying the chemical, kinetic, and microstructural factors controlling impurity driven corrosion. We describe the theoretical framework, model formulation, and numerical implementation in the Methods section. The detailed simulation results and future research directions are presented in the Results and Discussion sections.

\section{Results}\label{sec:results}
In this section, we present PF simulation results for the moisture-driven-corrosion in molten chloride salts under static, closed-system conditions. We model a closed system with no external addition or removal of impurities, alloy species, or corrosion products. The initial impurity concentration is finite, and corrosion evolves through coupled reaction and diffusion. Moisture is introduced as the primary impurity, while \(\mathrm{HCl}\) and \(\mathrm{CrCl_3}\) are treated as secondary species generated through reactions with the salt and alloy. Here, \(\mathrm{HCl}\) is the principal corrosive species, and \(\mathrm{CrCl_3}\) represents the dissolved product of selective Cr chlorination.

We first demonstrate the behavior of the various species using a 1D simulation. We then use 2D simulations to assess the impact of moisture, salt, and alloy composition, as well as the impact of grain size.  The simulation matrix used for the parametric study is summarized in Table~\ref{tab:parametric_matrix}, where the alloy and salt compositions are reported in wt.\%. A check mark indicates that the corresponding alloy-salt composition pair was simulated. For each checked case, five initial moisture concentrations were considered: \(c_{\mathrm{H_2O}}=0.001\), \(0.01\), \(0.05\), \(0.08\), and \(0.117\), respectively.

\begin{table}[tbph]
\centering
\caption{Summary of the parametric simulation matrix. Alloy Cr compositions are 
reported in mol.\%, while salt compositions are reported in wt.\%. A MgCl$_2$ 
content of 0 wt.\% corresponds to pure NaCl, while 100 wt.\% corresponds to 
pure MgCl$_2$.}
\label{tab:parametric_matrix}

\begin{tabular}{cccccc}
\toprule

\multirow{2}{*}{Cr in alloy (mol.\%)} 
& \multicolumn{5}{c}{MgCl$_2$ in salt (wt.\%)} \\

\cline{2-6}

& 0 & 35 & 54.2 & 75 & 100 \\

\hline

7
& - 
& \checkmark 
& \checkmark 
& \checkmark 
& - \\

13
& - 
& \checkmark 
& \checkmark 
& \checkmark 
& - \\

20
& \checkmark 
& \checkmark 
& \checkmark 
& \checkmark 
& \checkmark \\

\bottomrule
\end{tabular}

\end{table}
Except where noted, \(c_{\mathrm{H_2O}}=0.117\) and a Ni-20Cr alloy composition in mole percent, corresponding to approximately Ni-18Cr in weight percent, are used as the representative conditions. Additionally, for each condition in the parametric study, the simulations were continued to sufficiently long times to verify the saturated Cr mass-loss behavior. The long-time simulations confirmed that the Cr mass loss remained saturated, indicating that the final corrosion extent had been reached.

\subsection{1D Simulations}\label{1d}
\begin{figure}[tb]
\centering
 \begin{subfigure}[b]{0.32\linewidth}
     \centering
    \includegraphics[
        width=\linewidth,
         keepaspectratio
     ]{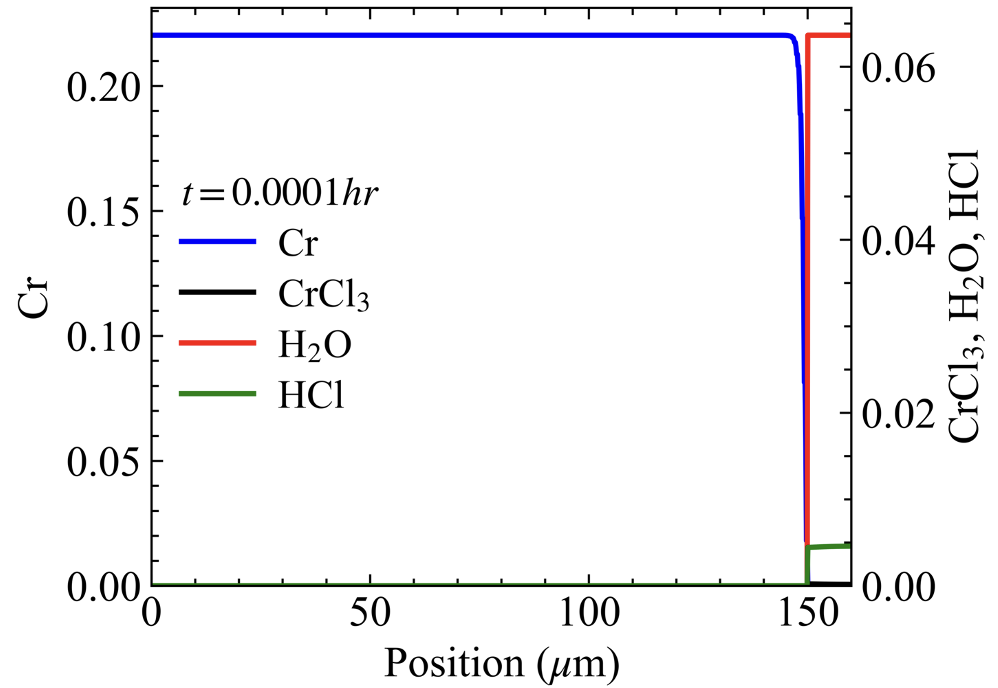}
     \caption{}
     \label{fig:conc-early}
 \end{subfigure}
\begin{subfigure}[b]{0.32\linewidth}
     \centering
     \includegraphics[
         width=\linewidth,
         keepaspectratio
     ]{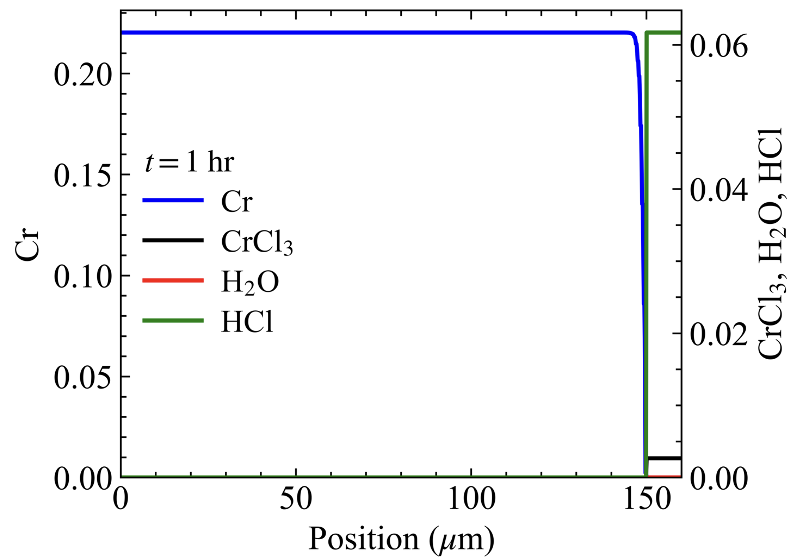}
     \caption{}
     \label{fig:conc-mid}
 \end{subfigure}
\begin{subfigure}[b]{0.32\linewidth}
     \centering
     \includegraphics[
         width=\linewidth,
         keepaspectratio
     ]{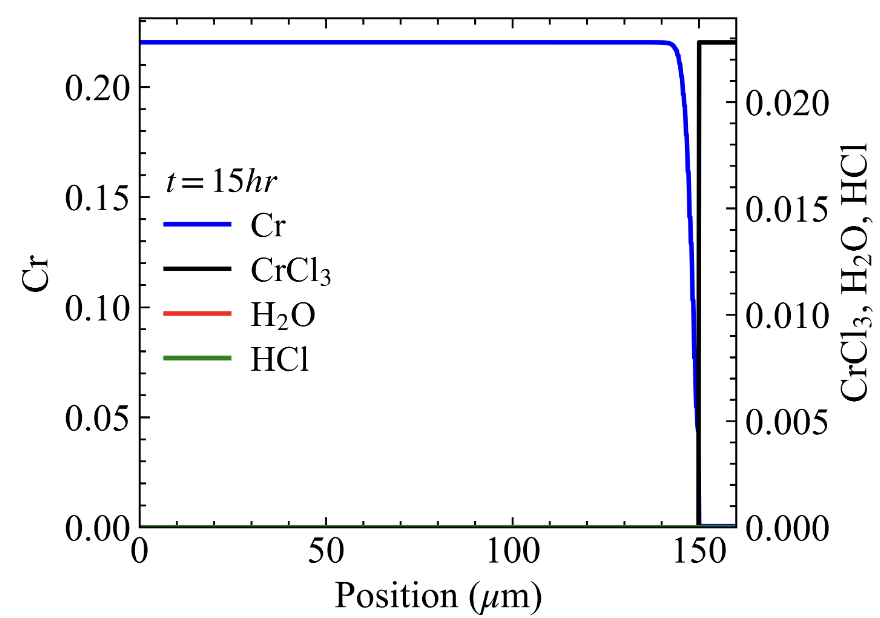}
     \caption{}
     \label{fig:conc-late}
 \end{subfigure}
 \begin{subfigure}[b]{0.32\linewidth}
     \centering
    \includegraphics[
        width=\linewidth,
         keepaspectratio
     ]{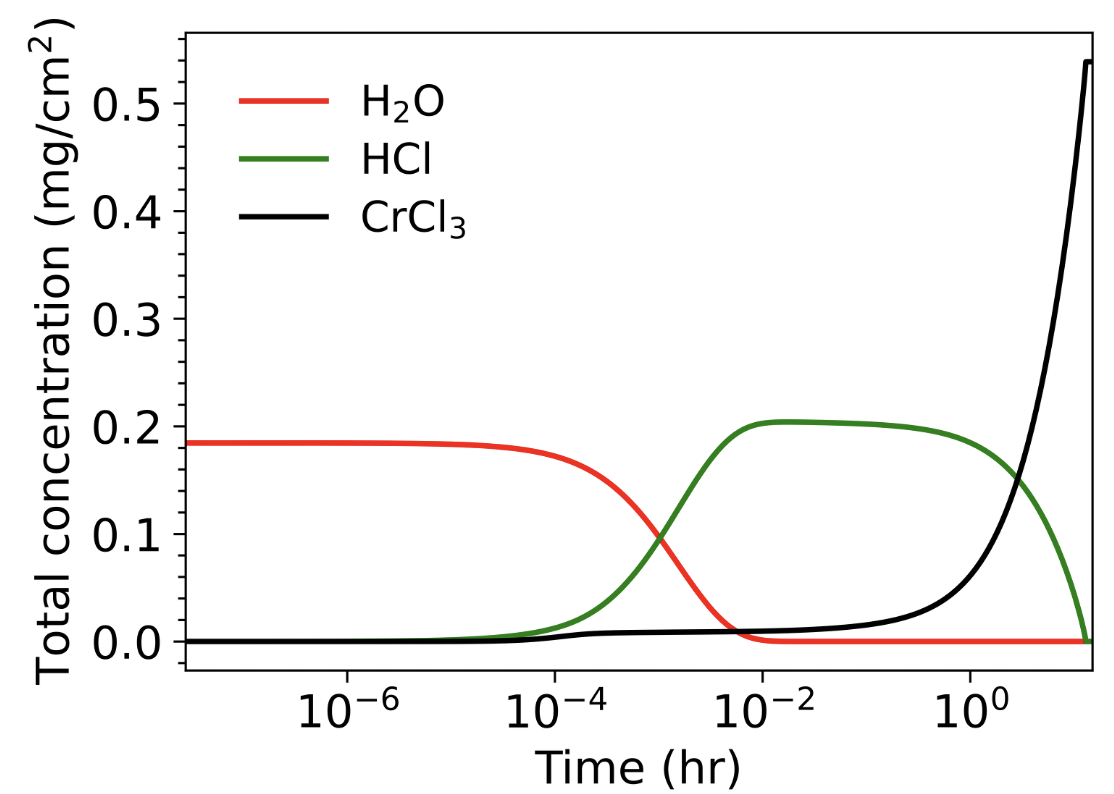}
     \caption{}
     \label{fig:specie-evolution}
 \end{subfigure}
\begin{subfigure}[b]{0.32\linewidth}
     \centering
     \includegraphics[
         width=\linewidth,
         keepaspectratio
     ]{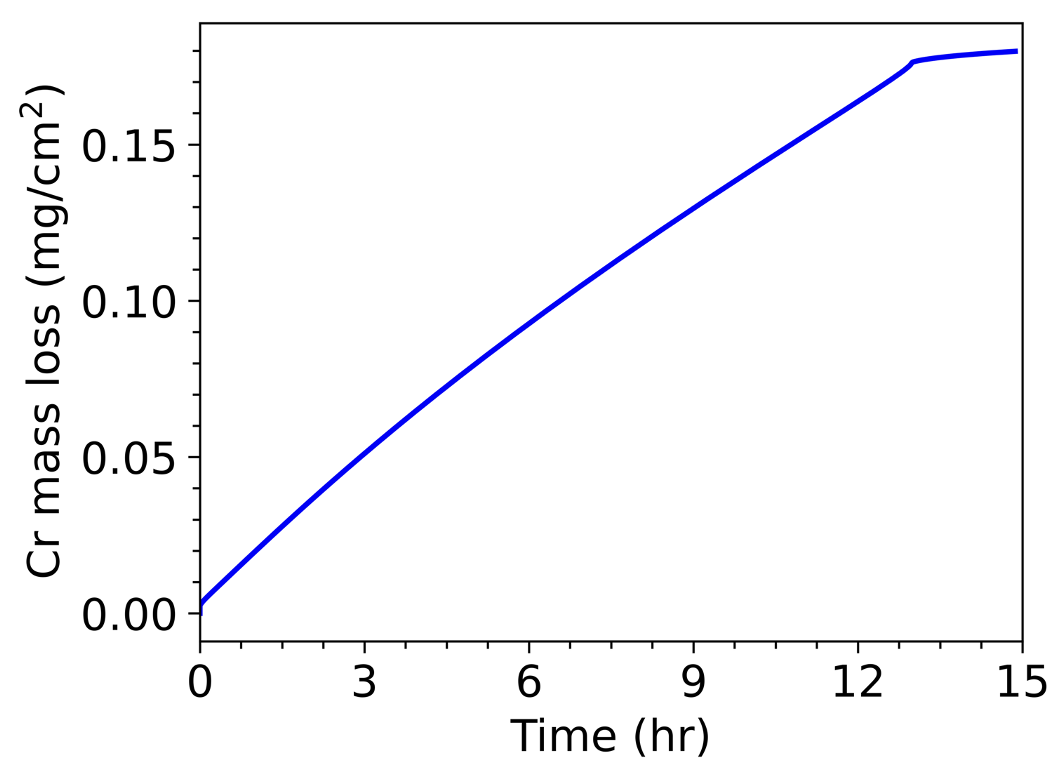}
     \caption{}
     \label{fig:mass-loss-evolution}
 \end{subfigure}
 \caption{Spatial and temporal evolution of corrosion in a 1D simulation of a Ni-20Cr alloy exposed to MgCl$_2$-NaCl molten salt with an initial H$_2$O mole fraction of 0.08.
Spatial concentration profiles of the atomic fraction of Cr, CrCl$_3$, H$_2$O,
and HCl across the alloy-salt domain are shown at (a) $10^{-4}$ hr,
(b) $1$ hr, and (c) 15 hr.
(d) Temporal evolution of total H$_2$O, HCl, and CrCl$_3$
mass in the salt ($\int_{salt} c_i dx$), illustrating impurity consumption
and corrosion-product accumulation.
(e) Cr mass loss as a function of
exposure time.}
\label{fig:moisture_effect_corrosion}
\end{figure}

To demonstrate the coupled evolution of impurity species, corrosion products, and selective Cr dissolution, a 1D simulation is performed for a Ni–20Cr alloy exposed to MgCl$_2$–NaCl molten salt at 973 K, with an initial H$_2$O mole fraction of 0.08. The simulation examines the spatial and temporal evolution of H$_2$O, HCl, CrCl$_3$, and Cr concentrations and the resulting corrosion behavior of the alloy. Figure~\ref{fig:moisture_effect_corrosion} presents the spatial atomic fraction profiles at three exposure times, together with the corresponding evolution of species transport and Cr mass loss over 15 hr. 

Figure~\ref{fig:conc-early} presents the spatial atomic fraction  profiles very early in the simulation ($10^{-4}$ hr). The Cr concentration has not changed from its initial value of approximately 0.22 across the alloy up to the alloy salt interface. At this early stage, the H$_2$O concentration in the salt is beginning to reduce due to the hydrolysis reaction, resulting in an increase in the HCl. However, very little of the HCl has reacted with Cr from the alloy to form CrCl$_3$.

After 1 hr, as shown in Fig.~\ref{fig:conc-mid}, the spatial distribution of the chemical species continues to evolve. In the salt, the H$_2$O is nearly consumed and the HCl has increased significantly. The Cr at the surface of the alloy undergoes a chlorination reaction with HCl to form CrCl. Depletion of Cr at the surface of the alloy has begun.

Figure~\ref{fig:conc-late} shows the concentration profiles after 15 hr of exposure. The HCl is now consumed and is at a similar level to the H$_2$O. The CrCl concentration in the salt is high. Due to the extensive formation of CrCl, the Cr-depleted region extends farther into the alloy. Thus, the impurities are consumed and the salt primarily contains corrosion products.

The temporal evolution of the total amount of H$_2$O, HCl, and CrCl$_3$ in the salt is examined in Fig.~\ref{fig:specie-evolution}, showing the coupled responses of the three species. The H$_2$O mass decreases rapidly during the initial stage of exposure, indicating substantial consumption of the initial moisture through the hydrolysis reactions incorporated into the model. This rapid reduction is accompanied by the formation of HCl, which is generated through the interaction of moisture with the chloride salt constituents. Although HCl initially increases rapidly, it subsequently decreases as it is consumed through Cr chlorination reactions. The HCl mass approaches zero after approximately 15 hr. As the HCl mass reduces, the CrCl$_3$ mass increases. The CrCl$_3$ mass reaches approximately 0.54 mg/cm$^2$ and plateaus after approximately 15 hr, since all available HCl has been consumed. The corresponding Cr mass loss from the alloy is presented in Fig.~\ref{fig:mass-loss-evolution}. It increases with time fairly linearly until it also plateaus after approximately 15 hr. The Cr depletion of the alloy only continues while the HCl impurity is available in the salt, and once it is no longer available, the depletion stops. Together, these results demonstrate the capability of the model to capture the coupled evolution of impurity chemistry, corrosion-product accumulation, and selective Cr depletion in a molten chloride salt environment.

\subsection{2D Simulations}\label{2d}
The preceding simulations demonstrate the model's capability to capture the coupled evolution of impurity species and the resulting corrosion behavior. Corrosion in real alloy-salt systems is influenced by several interconnected factors, including alloy composition, moisture content, molten salt composition, and microstructural morphology. ~\cite{liu2024elucidating, copeland2022assessing, feng2022grain, ronne2020revealing, liu2023temperature, bhave2023electrochemical}. To examine these effects, we extend our model to 2D while retaining the same coupled reaction-diffusion framework and use it to investigate the impact of these four factors. Note that Bhave et al.~\cite{bhave2023electrochemical} showed that 2D simulations under-predict the mass loss rate in polycrystalline domains compared to 3D simulations by around a factor of two, though they did correctly capture the general trends. We use 2D simulations here since they are much more computationally efficient and we are exploring general trends rather than the quantitative response.

Additionally, for the 2D simulations, we only simulate the active corrosion period; we stop the simulations once the reactive impurity is depleted. Although GB diffusion can continue beyond this point and cause local Cr redistribution, this late stage evolution does not represent additional impurity-driven corrosion. Therefore, we evaluate the final corrosion morphology, depth, and mass loss at the time the impurity is depleted. Unless otherwise stated, the simulations in this section are performed for Ni-20Cr (mole\%), 35 wt\% MgCl$_2$ (corresponding to salt mole fractions of $x_{\mathrm{NaCl}} = 0.75$ and $x_{\mathrm{MgCl_2}} = 0.25$.), initial $\mathrm{c_{H2O}} = 0.117$, and the grain structure with 80 grains shown in \cref{fig:initial-80-grain-alloy-microstructure}. Since the 1D simulation in the previous section shows the importance of the impurities on the corrosion, we first investigate the impact of initial moisture content in the salt on the Cr mass loss. We then investigate salt composition, alloy composition, and alloy grain size.

\subsubsection{Effect of Moisture Content}\label{moisture_chem2D}
\begin{figure}[tb]
\centering
\begin{subfigure}[b]{0.30\linewidth}
    \centering
    \includegraphics[
        width=\linewidth,
        keepaspectratio
    ]{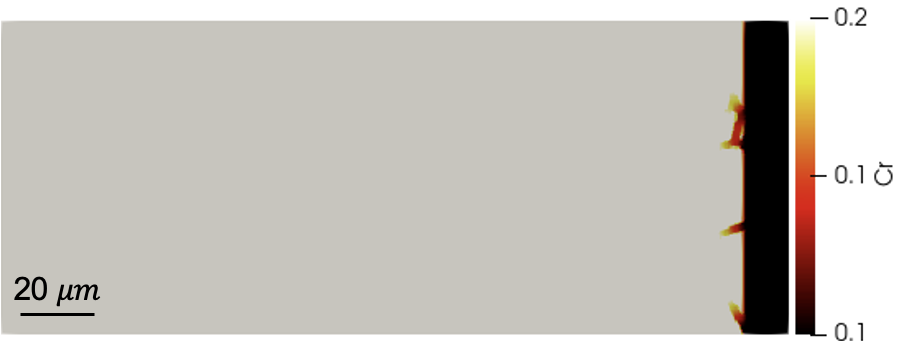}
    \caption{}
    \label{fig:alloy-composition1}
\end{subfigure}
\hspace{0.01\linewidth}
\begin{subfigure}[b]{0.30\linewidth}
    \centering
    \includegraphics[
        width=\linewidth,
        keepaspectratio
    ]{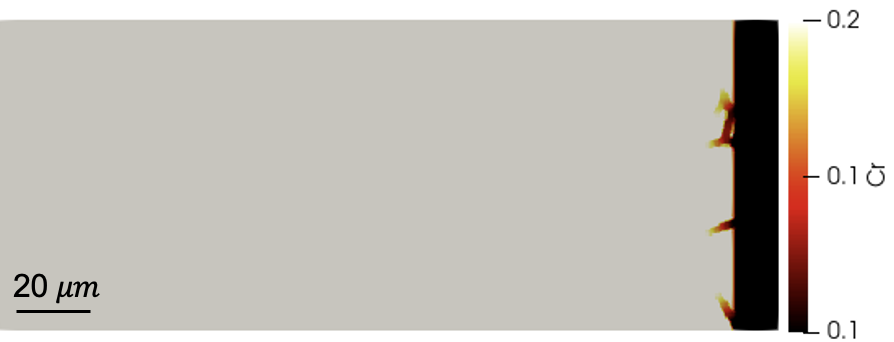}
    \caption{}
    \label{fig:alloy-composition2}
\end{subfigure}
\hspace{0.01\linewidth}
\begin{subfigure}[b]{0.30\linewidth}
    \centering
    \includegraphics[
        width=\linewidth,
        keepaspectratio
    ]{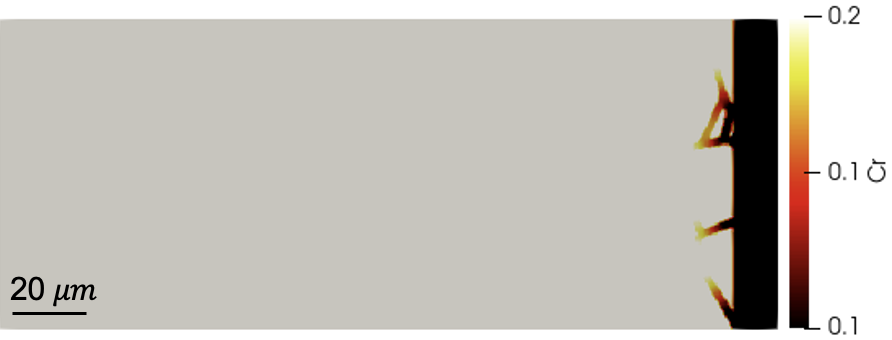}
    \caption{}
    \label{fig:alloy-composition3}
\end{subfigure}

\vspace{-0.15cm}
\begin{subfigure}[b]{0.30\linewidth}
    \centering
    \includegraphics[
        width=\linewidth,
        keepaspectratio
    ]{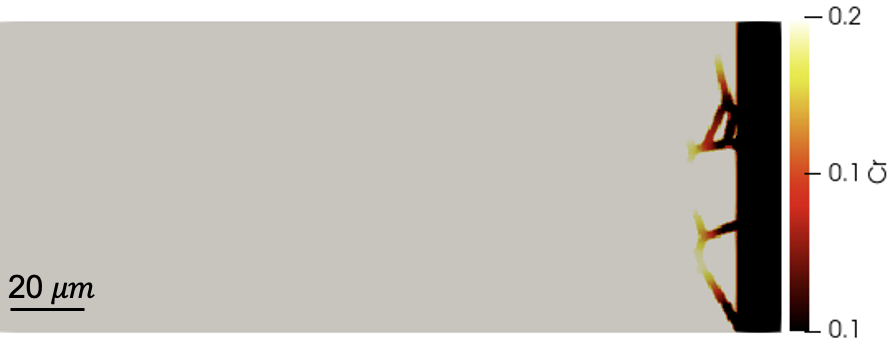}
    \caption{}
    \label{fig:alloy-composition4}
\end{subfigure}
\hspace{0.01\linewidth}
\begin{subfigure}[b]{0.30\linewidth}
    \centering
    \includegraphics[
        width=\linewidth,
        keepaspectratio
    ]{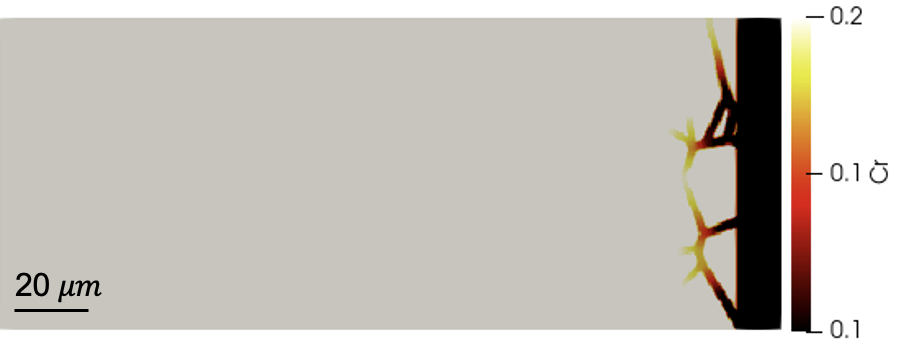}
    \caption{}
    \label{fig:alloy-composition5}
\end{subfigure}
\hspace{0.01\linewidth}
\begin{subfigure}[b]{0.32\linewidth}
    \centering
    \includegraphics[
        width=\linewidth,
        keepaspectratio
    ]{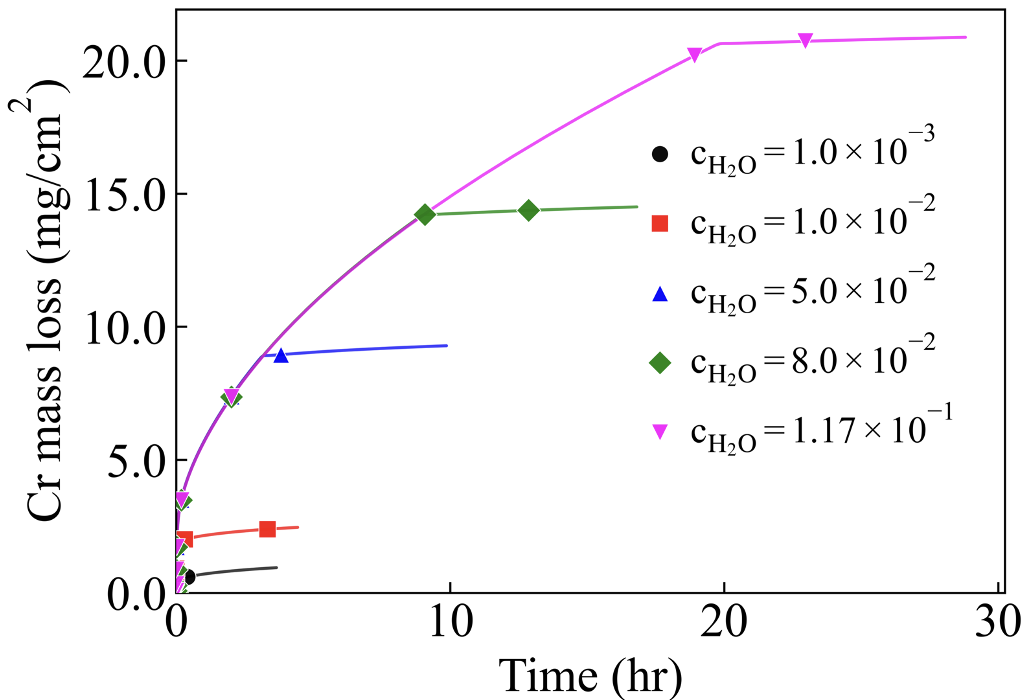}
    \caption{}
    \label{fig:moisture-effect-cr-mass-loss}
\end{subfigure}
    \begin{subfigure}[b]{0.32\linewidth}
        \centering
        \includegraphics[
            width=\linewidth,
            keepaspectratio
        ]{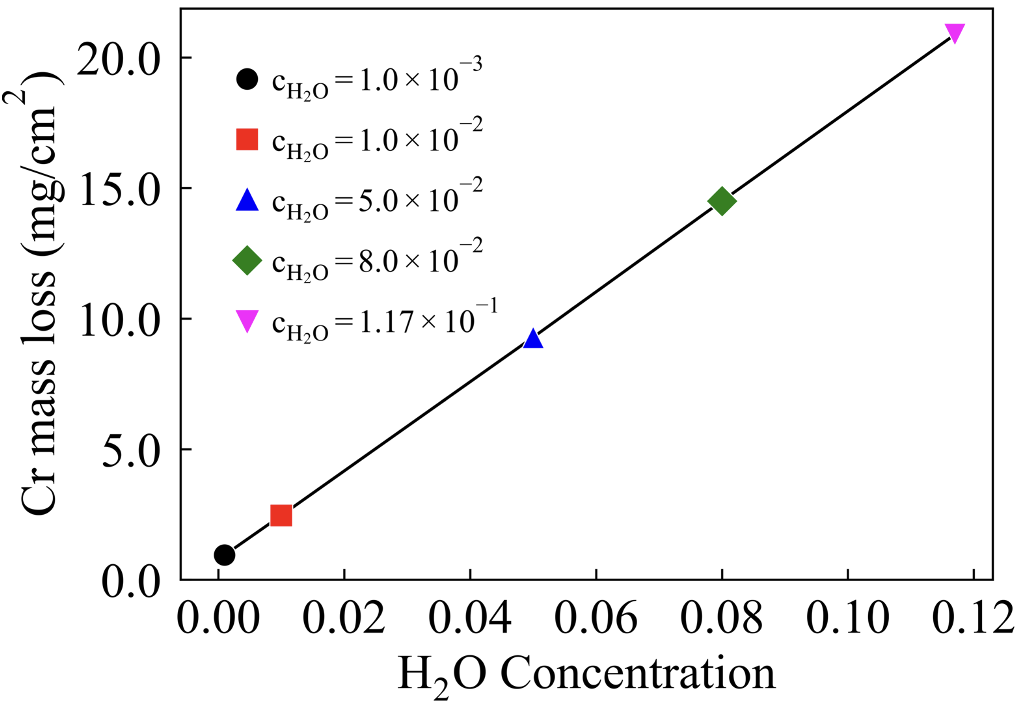}
        \caption{}
        \label{fig:loss-water-conc}
    \end{subfigure}
    \begin{subfigure}[b]{0.32\linewidth}
        \centering
        \includegraphics[
            width=\linewidth,
            keepaspectratio
        ]{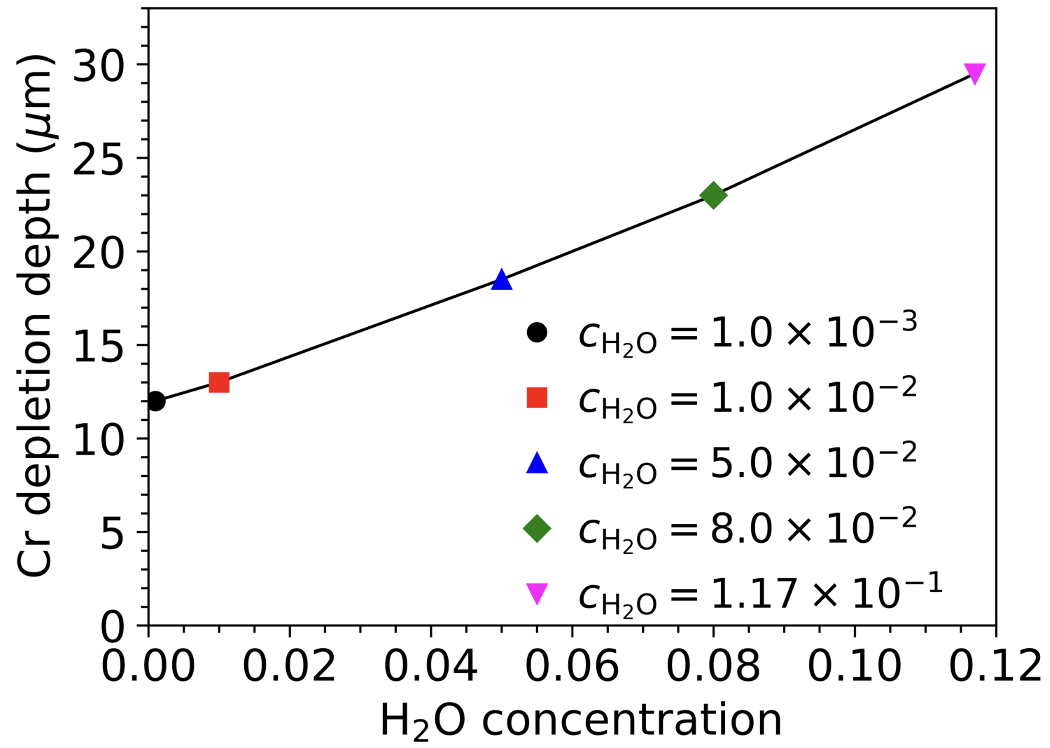}
        \caption{}
        \label{fig:2Ddepth-water-conc}
    \end{subfigure}
\caption[Effect of initial H$_2$O content on Ni-20Cr corrosion.]
{Effect of the initial H$_2$O content on the corrosion behavior of Ni-20Cr exposed to 35 wt.\% MgCl$_2$ molten salt. 
(a)--(e) Spatial distributions of Cr atomic fraction once the HCl concentration is depleted for $c_{\mathrm{H_2O}}=0.001$, 0.01, 0.05, 0.08, and 0.117, respectively. (f) Time evolution of Cr mass loss. (g) Final Cr mass loss and (h) Cr depletion depth as a function of the initial H$_2$O concentration.}
\label{fig:2Deffect-moisture-chemistry}
\end{figure}

Figures~\ref{fig:alloy-composition1}-~\ref{fig:alloy-composition5} show the Cr concentration distributions once the HCl concentration is depleted for initial $\mathrm{c_{H_2O}}$= 0.001, 0.01, 0.05, 0.08, and 0.117, respectively. For the lower moisture concentrations, $\mathrm{c_{H_2O}}$ = 0.001 and 0.01, Cr depletion along the GBs is small and remains localized near the alloy-salt interface. As the moisture content increases, the Cr depletion extends farther along the GBs. The highest moisture case, $\mathrm{c_{H_2O}} =$ 0.117, exhibits the most pronounced Cr depletion with the largest connected GB depletion network. 

This trend becomes more evident when we quantify the Cr mass loss for different moisture contents as shown in \cref{fig:moisture-effect-cr-mass-loss}. The mass loss in the lower moisture cases ($\mathrm{c_{H_2O}} = 0.001, 0.01$) reach saturation rapidly, whereas the moderate to high moisture cases ($\mathrm{c_{H_2O}} = 0.05, 0.08, 0.117$) continue to lose Cr over a longer time before approaching the plateau. The actual mass loss rate before saturation is independent of the moisture content, showing that moisture governs the final Cr mass loss but not the corrosion rate. The final Cr mass loss increases linearly with increasing $\mathrm{c_{H_2O}}$ concentration, as shown in \cref{fig:loss-water-conc}. 

In addition to the total mass loss, we quantify the final Cr depletion depth by determining the distance from the alloy--salt interface to the deepest location in the alloy where the local Cr concentration remains below 99\% of the initial Cr concentration, as shown in \cref{fig:2Ddepth-water-conc}. 
The corrosion depth increases linearly with initial H$_2$O concentration, similar to the final Cr mass loss. Thus, increasing the initial moisture concentration enhances both the amount of Cr mass loss and the depth of Cr depletion.

\subsubsection{Effect of Salt Composition}\label{salt_chem}
\begin{figure}[tbp]
\centering
\begin{subfigure}[b]{0.31\linewidth}
    \centering
    \includegraphics[
        width=\linewidth,
        keepaspectratio
    ]{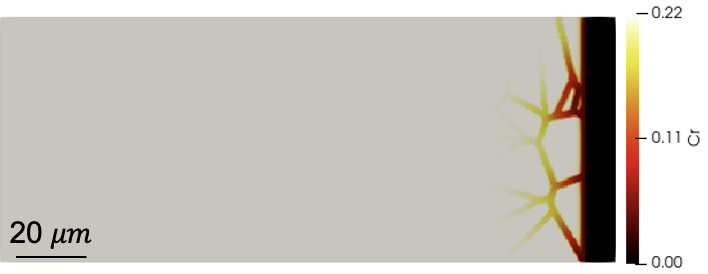}
    \caption{}
    \label{fig:E-COMP}
\end{subfigure}
\hspace{0.01\linewidth}
\begin{subfigure}[b]{0.31\linewidth}
    \centering
    \includegraphics[
        width=\linewidth,
        keepaspectratio
    ]{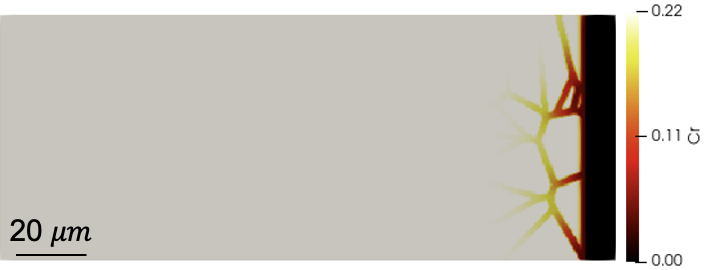}
    \caption{}
    \label{fig:A-COMP}
\end{subfigure}
\hspace{0.01\linewidth}
\begin{subfigure}[b]{0.31\linewidth}
    \centering
    \includegraphics[
        width=\linewidth,
        keepaspectratio
    ]{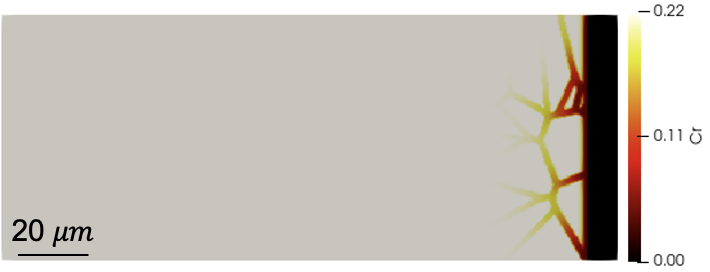}
    \caption{}
    \label{fig:B-COMP}
\end{subfigure}
\hspace{0.01\linewidth}

\begin{subfigure}[b]{0.31\linewidth}
    \centering
    \includegraphics[
        width=\linewidth,
        keepaspectratio
    ]{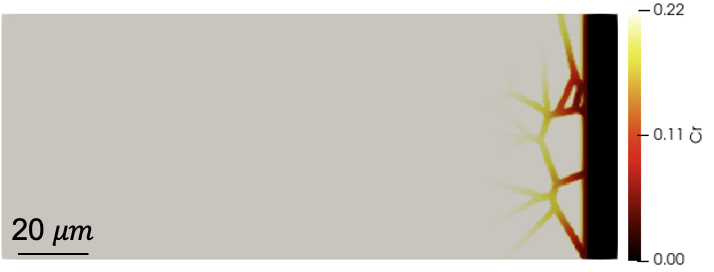}
    \caption{}
    \label{fig:C-COMP}
\end{subfigure}
\begin{subfigure}[b]{0.31\linewidth}
    \centering
    \includegraphics[
        width=\linewidth,
        keepaspectratio
    ]{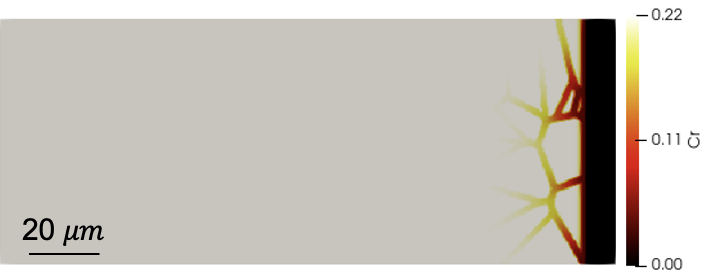}
    \caption{}
    \label{fig:D-COMP}
\end{subfigure}
\hspace{0.01\linewidth}

\begin{subfigure}[b]{0.32\linewidth}
    \centering
    \includegraphics[
        width=\linewidth,
        keepaspectratio
    ]{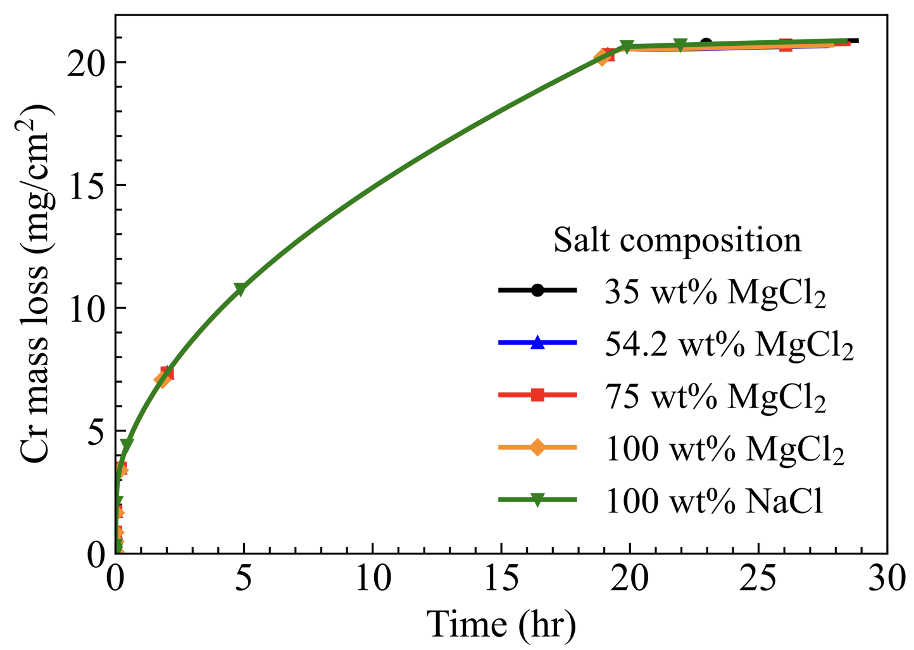}
    \caption{}
    \label{fig:SALT-LOSS}
\end{subfigure}
\caption{Effect of molten salt composition on the corrosion behavior of Ni-20Cr with an initial moisture concentration of $c_{\mathrm{H_2O}} = 0.117$. (a)--(e) Spatial distributions of  Cr atomic fractions once the HCl is depleted for salt compositions of 0 wt\%, 35 wt\%, 54.2 wt\%, 75 wt\%, and 100 wt\% MgCl$_2$, respectively. (f) Time evolution of Cr mass loss.}
\label{fig:effect-salt-composition}
\end{figure}

Figures \ref{fig:E-COMP}--\ref{fig:D-COMP} present the spatial Cr concentration distributions once the HCl concentration is depleted for salt compositions of 0 wt\% (100 wt\% NaCl), 35 wt\%, 54.2 wt\%, 75 wt\%, and 100 wt\% MgCl$_2$, respectively. Despite the substantial variation in salt composition, the overall depletion morphology and penetration patterns along the GBs remain comparable. The corresponding Cr mass loss evolution in Fig.~\ref{fig:SALT-LOSS} further indicates that the salt composition has little impact. All five compositions exhibit nearly overlapping mass loss curves. The final mass loss decreases slightly with increasing MgCl$_2$, but the effect is very small.

Although MgCl$_2$ and NaCl contribute differently to HCl generation through their respective hydrolysis reactions, the nearly identical corrosion responses show that variations in salt composition do not produce substantial differences in the corrosion driving force within the present model. The corrosion is driven by the impurity concentration, not by the salt composition.

\subsubsection{Effect of Alloy Composition}
\begin{figure}[tbp]
\centering
\begin{subfigure}[b]{0.31\linewidth}
    \centering
    \includegraphics[
        width=\linewidth,
        keepaspectratio
    ]{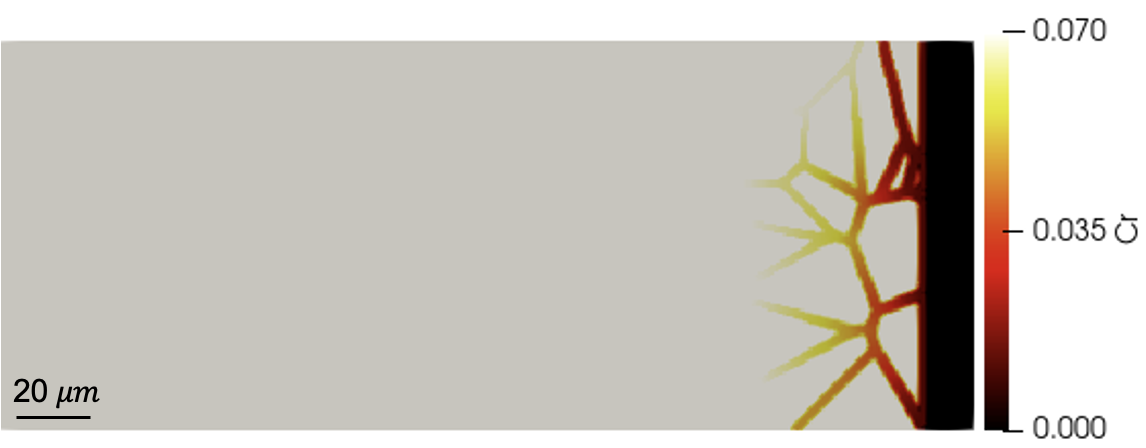}
    \caption{}
    \label{fig:ni-7cr}
\end{subfigure}
\hspace{0.01\linewidth}
\begin{subfigure}[b]{0.31\linewidth}
    \centering
    \includegraphics[
        width=\linewidth,
        keepaspectratio
    ]{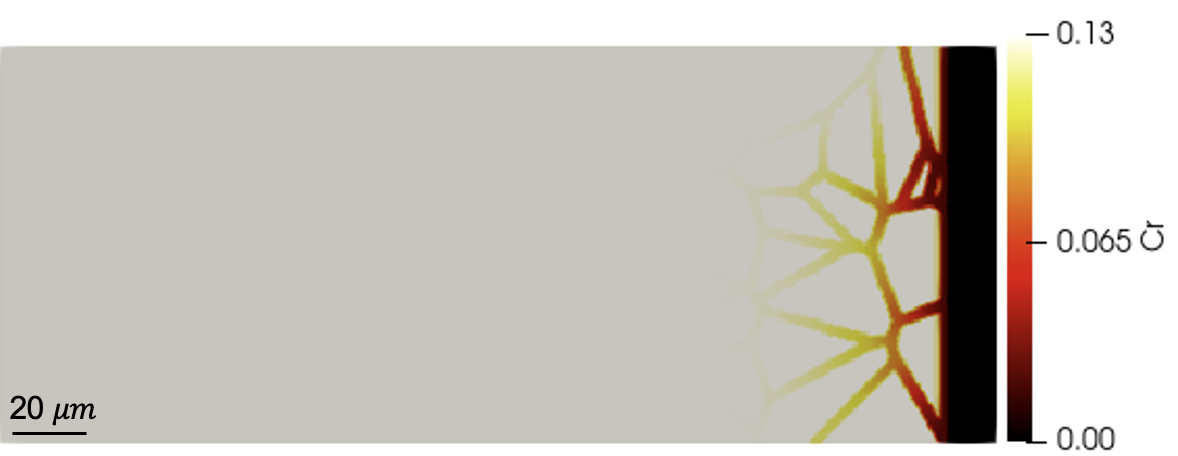}
    \caption{}
    \label{fig:ni-13cr}
\end{subfigure}
\hspace{0.01\linewidth}
\begin{subfigure}[b]{0.31\linewidth}
    \centering
    \includegraphics[
        width=\linewidth,
        keepaspectratio
    ]{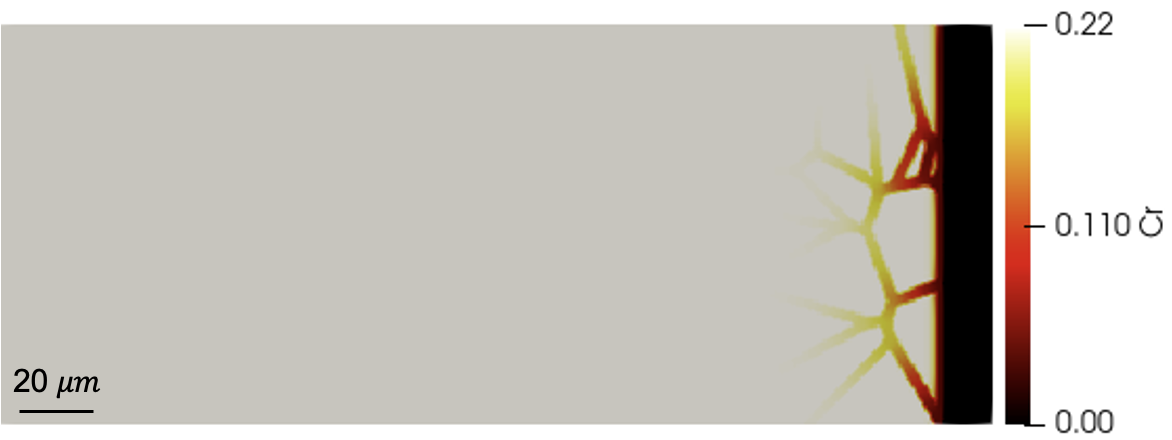}
    \caption{}
    \label{fig:ni-20cr}
\end{subfigure}

\vspace{-0.15cm}

\begin{subfigure}[b]{0.32\linewidth}
    \centering
    \includegraphics[
        width=\linewidth,
        keepaspectratio
    ]{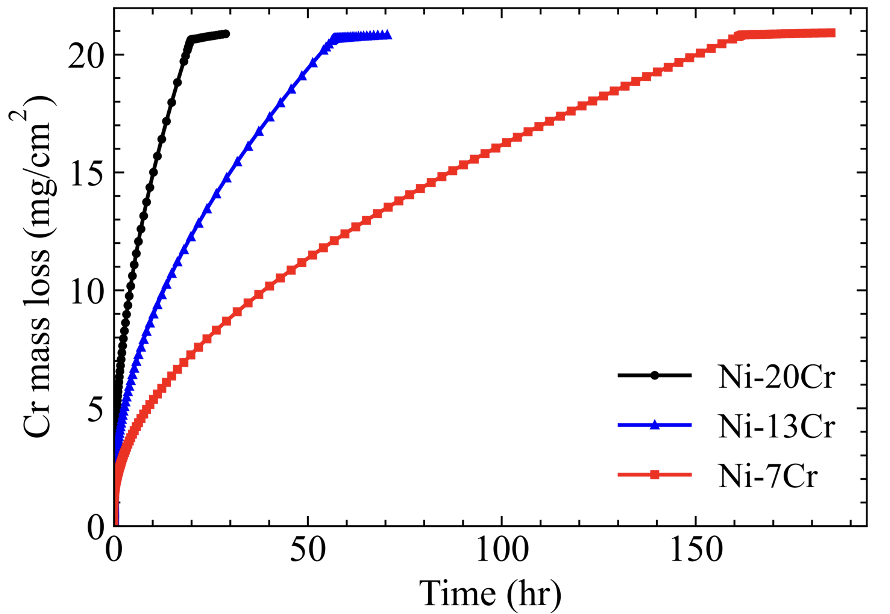}
    \caption{}
    \label{fig:mass-loss-response-alloy-composition}
\end{subfigure}
\hspace{0.01\linewidth}
\begin{subfigure}[b]{0.32\linewidth}
    \centering
    \includegraphics[
        width=\linewidth,
        keepaspectratio
    ]{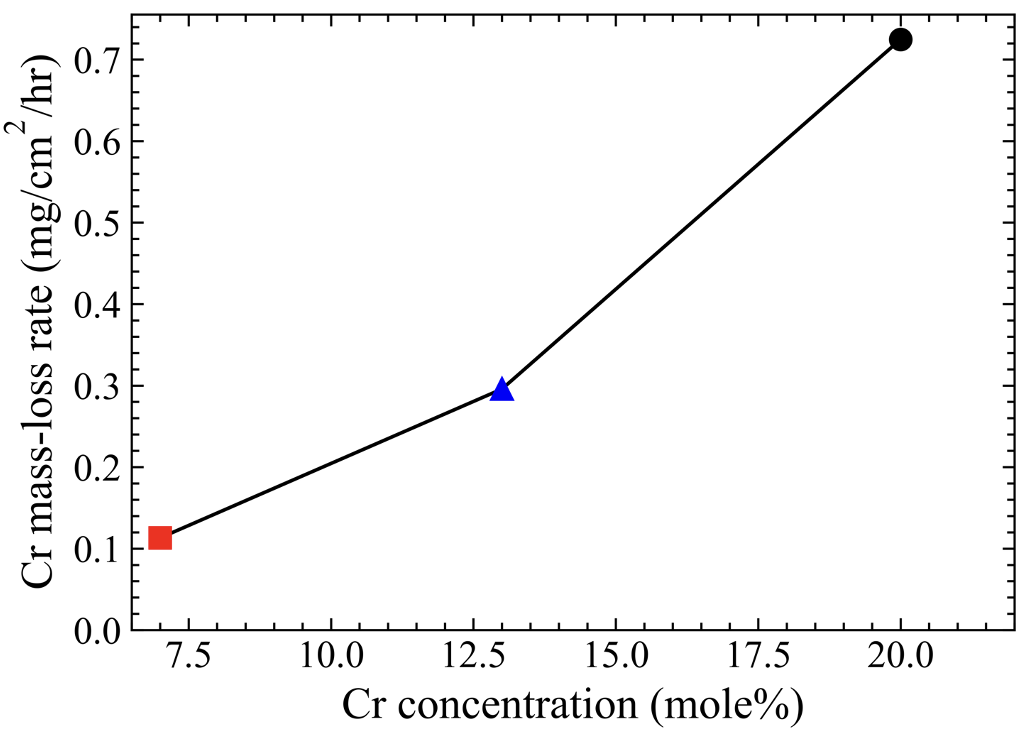}
    \caption{}
    \label{fig:rate-to-cr-con}
\end{subfigure}
\begin{subfigure}[b]{0.32\linewidth}
    \centering
    \includegraphics[
        width=\linewidth,
        keepaspectratio
    ]{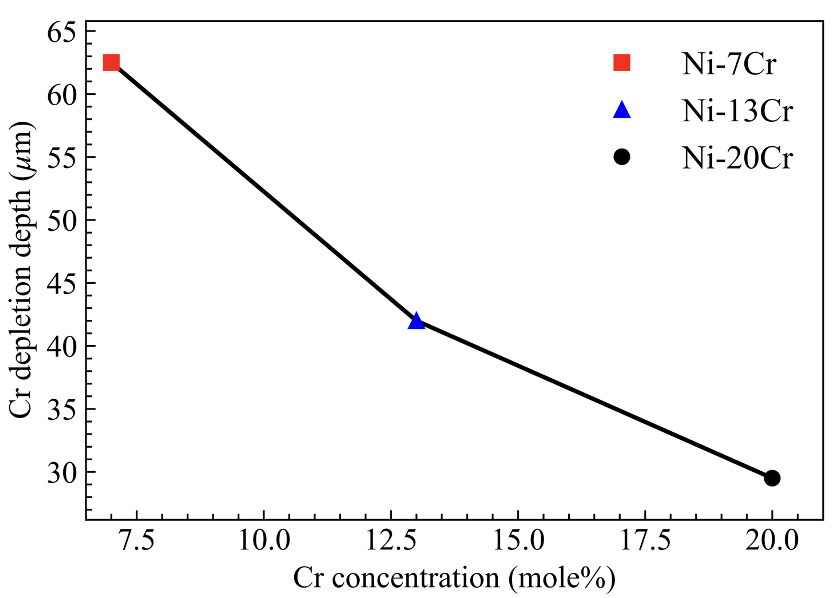}
    \caption{}
    \label{fig:cr-depth-profile-to-alloy}
\end{subfigure}
\caption[Effect of alloy Cr content on Ni--Cr corrosion.]
{Effect of alloy Cr content on the corrosion behavior of Ni--Cr alloys. 
(a)--(c) Final spatial distributions of Cr concentration with Ni-7Cr, Ni-13Cr, and Ni-20Cr, respectively. 
(d) Time evolution of Cr mass loss. 
(e) Cr mass-loss rate and
(f) Cr depletion depth versus the alloy Cr concentration.}
\label{fig:effect-alloy-composition}
\end{figure}

\Cref{fig:ni-7cr,fig:ni-13cr,fig:ni-20cr} show the final Cr concentration distributions for Ni-7Cr, Ni-13Cr and Ni-20Cr alloy systems, respectively. The spatial extent of the depleted region near the alloy-salt interface depends on the alloy composition. The alloy with less Cr exhibits a more extended depleted region, while the alloy with more Cr shows a more localized Cr depletion zone.

The corresponding Cr mass loss is displayed in \cref{fig:mass-loss-response-alloy-composition}. In contrast to the moisture content which did not change the mass loss curve but impacted the final mass loss, the alloy composition does not change the final mass loss but does impact how quickly it achieves that mass loss. The mass loss rate, defined as the final mass loss divided by the final time, increases systematically with alloy Cr content, as shown in \cref{fig:rate-to-cr-con}. Thus, the Ni-20Cr reaches saturation earliest, followed by Ni-13 Cr and Ni-7Cr. 

The impact of the alloy composition on the corrosion depth is quite different, as shown in \cref{fig:cr-depth-profile-to-alloy}. The Cr depletion depth decreases with increasing alloy Cr content. Thus, variation in the alloy composition affects both the corrosion kinetics and the corrosion depth, but the two metrics show opposite trends. A higher Cr concentration leads to faster Cr mass loss kinetics, whereas lower Cr content results in deeper relative Cr depletion along the GBs. 

\subsubsection{Effect of Grain Size}\label{micros_chem}
\begin{figure}[tb]
\centering
\begin{subfigure}[b]{0.285\linewidth}
    \centering
    \includegraphics[width=\linewidth,keepaspectratio]{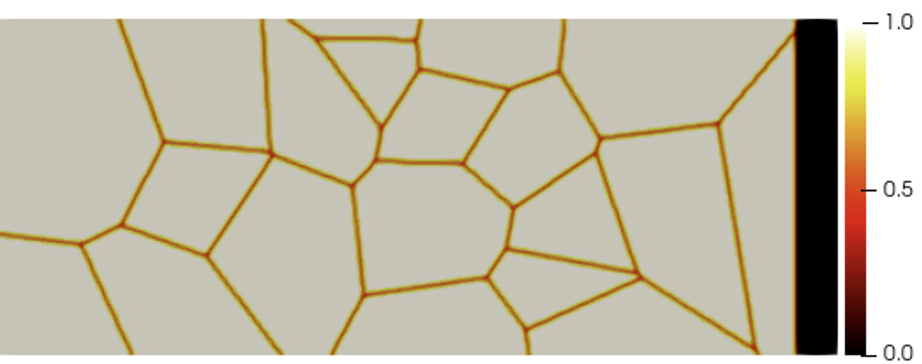}
    \caption{}
    \label{fig:initial-20-grain}
\end{subfigure}
\begin{subfigure}[b]{0.285\linewidth}
    \centering
    \includegraphics[width=\linewidth,keepaspectratio]{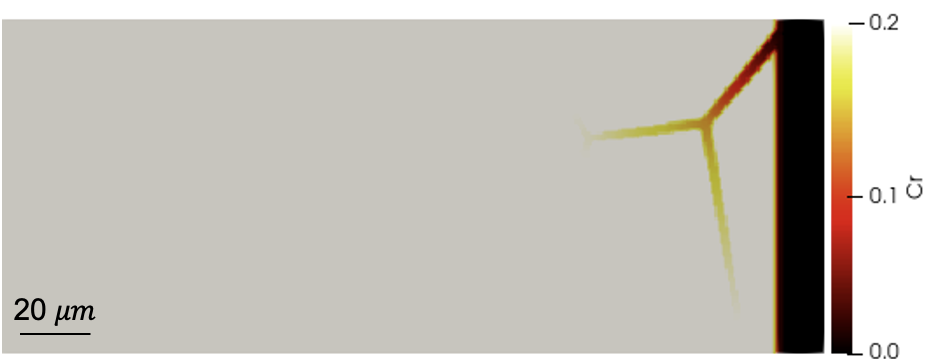}
    \caption{}
    \label{fig:cr-loss-profile-20-grain}
\end{subfigure}
\par\medskip

\begin{subfigure}[b]{0.285\linewidth}
    \centering
    \includegraphics[width=\linewidth,keepaspectratio]{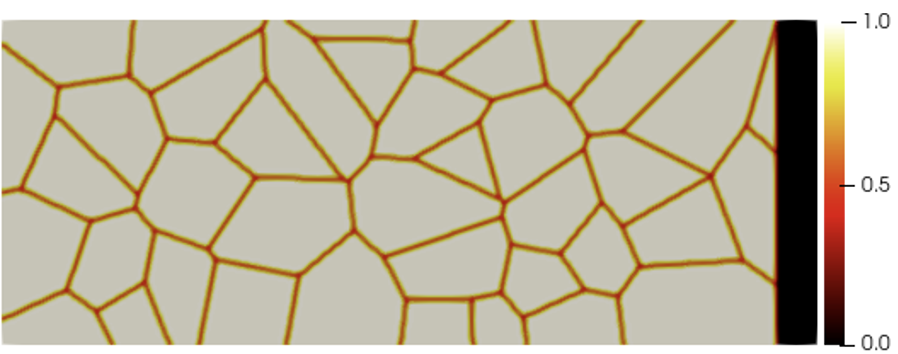}
    \caption{}
    \label{fig:initial-80-grain}
\end{subfigure}
\begin{subfigure}[b]{0.285\linewidth}
    \centering
    \includegraphics[width=\linewidth,keepaspectratio]{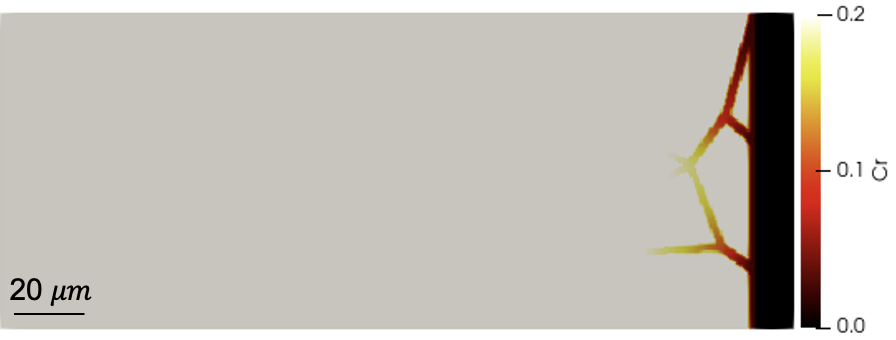}
    \caption{}
    \label{fig:cr-loss-profile-80-grain}
\end{subfigure}
\par\medskip

\begin{subfigure}[b]{0.285\linewidth}
    \centering
    \includegraphics[width=\linewidth,keepaspectratio]{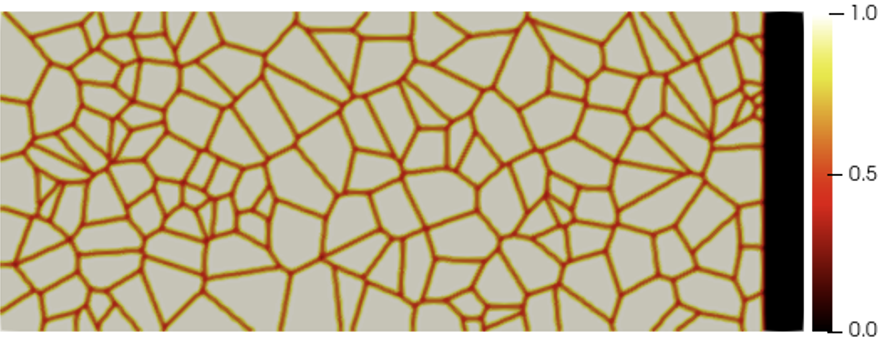}
    \caption{}
    \label{fig:initial-160-grain}
\end{subfigure}
\begin{subfigure}[b]{0.285\linewidth}
    \centering
    \includegraphics[width=\linewidth,keepaspectratio]{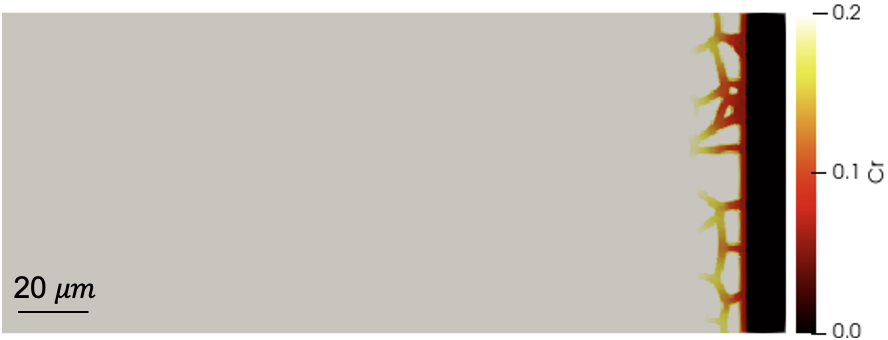}
    \caption{}
    \label{fig:cr-loss-profile-160-grain}
\end{subfigure}
\par\medskip

\begin{subfigure}[b]{0.32\linewidth}
    \centering
    \includegraphics[width=\linewidth,keepaspectratio]{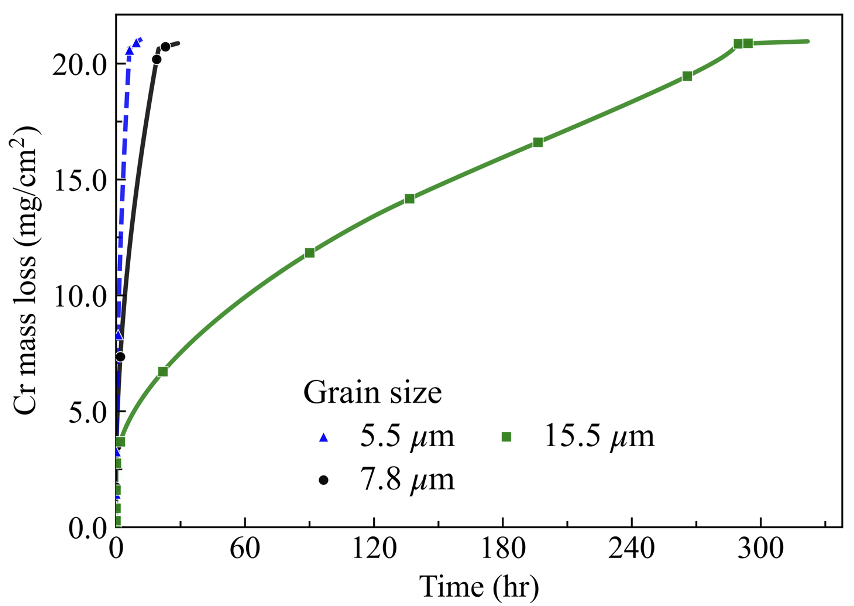}
    \caption{}
    \label{fig:cr-loss-plot-grain-effect}
\end{subfigure}
\begin{subfigure}[b]{0.32\linewidth}
    \centering
    \includegraphics[width=\linewidth,keepaspectratio]{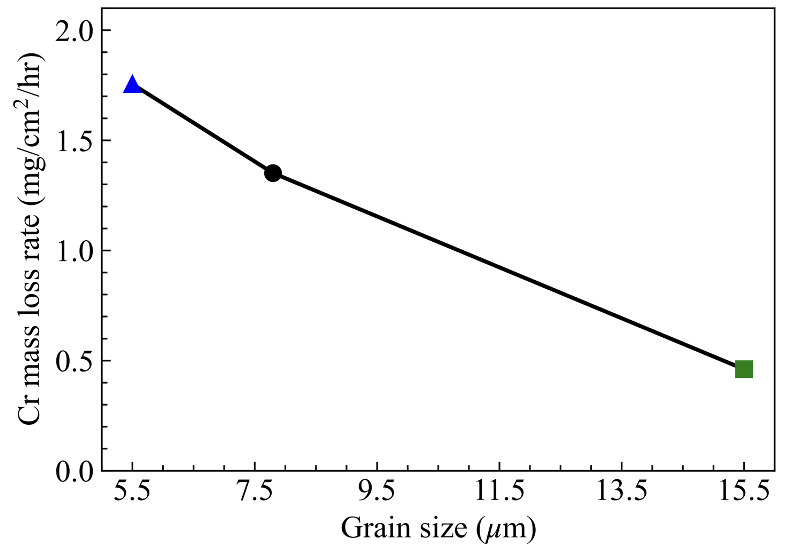}
    \caption{}
    \label{fig:grain-loss}
\end{subfigure}
\begin{subfigure}[b]{0.32\linewidth}
    \centering
    \includegraphics[width=\linewidth,keepaspectratio]{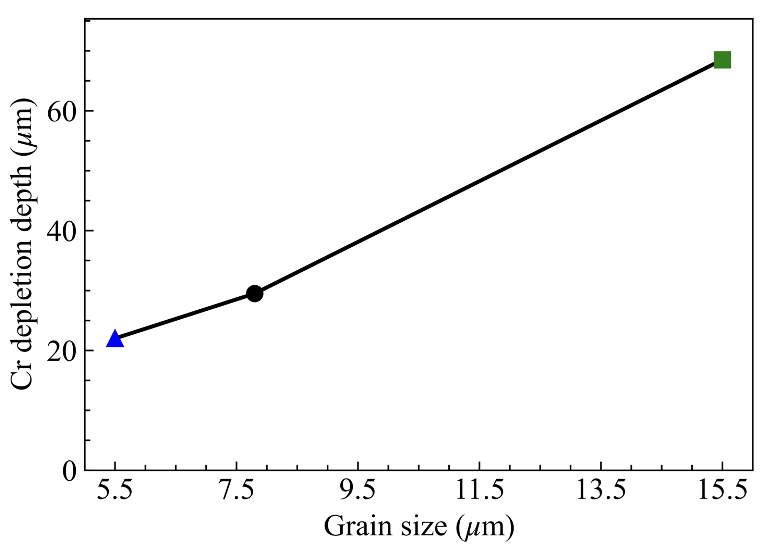}
    \caption{}
    \label{fig:grain-depth}
\end{subfigure}
\caption{Effect of the grain size on the corrosion behavior of Ni-20Cr exposed to molten 35 wt.\% MgCl$_2$ salt. (a), (c) and (e) Initial grain structures with 15.5 $\mu$m grain size (20 grains), 7.8 $\mu$m grain size (80 grains) and 5.5 $\mu$m grain size (160 grains) respectively. (b), (d) and (f) Final spatial distributions of the Cr atomic fractions for (a), (c) and (e), respectively. (g) Time evolution of the Cr mass loss for the three grain sizes. (h) Mass loss rate and (i) Corrosion depth versus grain size.}
\label{fig:grain-density-effect}
\end{figure}

To investigate the impact on grain size, we simulate the corrosion of grain structures with different numbers of grains, as shown in \cref{fig:initial-20-grain,fig:initial-80-grain,fig:initial-160-grain}. \Cref{fig:cr-loss-profile-20-grain,fig:cr-loss-profile-80-grain,fig:cr-loss-profile-160-grain} show the final Cr concentration distributions for the grain structure with 20 grains, with an average grain size of 15.5 $\mu$m, 80 grains, with an average grain size of 7.8 $\mu$m and 160 grains, with an average grain size of 5.5 $\mu$m. The larger average grain size has a lower GB density, resulting in a relatively limited depletion network. The smaller grain size, with a higher GB density, produces a more extensive and heterogeneous Cr-depleted region. 

This faster redistribution is also reflected in the Cr mass loss shown in \cref{fig:cr-loss-plot-grain-effect}. The 160 grain case exhibits a faster increase in Cr mass loss and reaches saturation earlier than the 20 and 80 grain cases. However, both cases approach a similar final mass loss. The corresponding Cr mass loss rates shown in \cref{fig:grain-loss} indicates that increasing the average grain size from 5.5 to 15.5 $\mu$m decreases the Cr mass loss rate from approximately 1.76 to 0.46 mg/cm$^2$/hr, consistent with enhanced Cr transport
through the greater density of grain boundaries. Whereas, \cref{fig:grain-depth} shows that the maximum Cr depletion depth increases from approximately 22.0 to 68.0 $\mu$m as the grain size increases from 5.5 to 15.5 $\mu$m. This indicates that the smaller grain microstructure promotes faster overall Cr removal, whereas the larger grain microstructure exhibits deeper localized Cr depletion. These results show that mass loss decreases with increasing alloy grain size, which is consistent with results from past simulations \cite{bhave_effect_2025} and experiments ~\cite{muransky2019molten, wang2016effect}. 

\section{Discussion}\label{sec:discussion}
In this work, we develop a moisture-driven reaction transport PF model to investigate the corrosion kinetics of Ni-Cr alloys in a chloride based $\mathrm{MgCl_2\!-\!NaCl}$ molten salt system. The PF model incorporates the principal chemical reactions, species transport, and thermodynamic driving forces associated with moisture-induced corrosion and selective Cr dissolution. It is based on the model from Bhave et al.~\cite{bhave2023electrochemical}, and it makes some of the same assumptions, including isotropic GB properties and the conserved current condition. There is clear experimental evidence that GB corrosion varies with GB character \cite{evered_synergistic_2026}, so anisotropic GB properties should be added in future work.

The model is an improvement over past PF molten salt corrosion models because it captures the coupled reaction and diffusion processes associated with moisture-driven corrosion in molten chloride salts, but several limitations remain. The current formulation uses an effective free energy description of the reactive salt species and does not explicitly resolve the complete salt thermodynamics, species activities, or evolution of the salt redox state. The Cr chloride chemistry is also simplified by treating $\mathrm{CrCl_3}$ as the final corrosion product. In actual chloride systems, corrosion may involve the formation of intermediate $\mathrm{CrCl_2}$ followed by oxidation to $\mathrm{CrCl_3}$, which can alter the salt redox state and the driving force for continued Cr dissolution~\cite{wang2017corrosion,ding2019molten}. In addition, the model does not account for $\mathrm{Cr_2O_3}$ formation, dissolution, or chlorination, processes that may affect the competition between oxide-mediated protection and chloride-driven Cr depletion~\cite{lei2024corrosion}. These simplifications were made to keep the model computationally tractable and to isolate the dominant moisture-driven corrosion mechanism. Future extensions should incorporate explicit 
Cr(II)/Cr(III) speciation, oxide chemistry, and activity based salt thermodynamics to improve the predictive capability of the model.

Despite these simplifications, the model captures the coupled reaction and diffusion processes associated with moisture-driven Cr corrosion in molten chloride salts. The corrosion mechanism involves two sequential processes: hydrolysis of chloride salt constituents, which generates HCl, followed by HCl-mediated Cr chlorination and the formation of Cr-containing corrosion products. Consequently, the corrosion response depends on the evolving availability of reactive HCl, which is simultaneously produced through hydrolysis and consumed during Cr dissolution.

The temporal evolution of H$_2$O, HCl, and CrCl$_3$ in Fig.~\ref{fig:specie-evolution} demonstrates the coupling between impurity chemistry and corrosion. Rapid H$_2$O consumption is accompanied by initial HCl generation, followed by its gradual depletion through subsequent corrosion reactions. Meanwhile, CrCl$_3$ accumulates before approaching a plateau, reflecting the progressive formation of chromium-containing corrosion products. The corresponding Cr mass loss in Fig.~\ref{fig:mass-loss-evolution} increases with exposure time before leveling off, consistent with declining HCl availability and reduced CrCl$_3$ formation. Overall, these results demonstrate that moisture-driven corrosion is governed by the coupled evolution of hydrolysis, HCl-mediated chlorination, and Cr transport.

The weak dependence of Cr mass loss on the MgCl$_2$/NaCl ratio indicates that, under the static closed system conditions considered here, the corrosion response is not controlled primarily by the relative abundance of MgCl$_2$ as shown in Fig~\ref{fig:effect-salt-composition}. Instead, the finite initial moisture inventory imposes a stronger constraint on the amount of HCl that can be generated and, consequently, on the extent of Cr dissolution. Once sufficient HCl is produced to sustain Cr chlorination, further changes in the MgCl$_2$/NaCl ratio have only a limited effect on the final Cr mass loss.

The alloy composition studies reveal two distinct effects of Cr content on the corrosion response. Increasing the alloy Cr content enhances the Cr mass-loss rate by increasing the local availability of Cr at the alloy--salt interface, as shown in \cref{fig:rate-to-cr-con}. As a result, Cr rich alloys can sustain faster Cr dissolution once HCl is generated. The impact of decreasing the grain size is similar, as shown in \cref{fig:grain-loss}, since it increases the number of fast diffusion pathways. However, the final Cr mass loss remains largely constrained by the finite supply of reactive impurities and therefore varies only weakly with alloy composition under the conditions considered.

The spatial extent of Cr depletion does not follow the same trend as the Cr mass loss rate. Although alloys with higher Cr content exhibit faster Cr mass loss kinetics, alloys with lower Cr content show deeper Cr depletion along the GBs (see \cref{fig:cr-depth-profile-to-alloy}). This behavior arises because the lower Cr alloy contains a smaller Cr reservoir. As Cr is removed during corrosion, the local Cr supply near the alloy-salt interface is depleted more rapidly, causing the depletion zone to extend farther into the alloy along the GBs. However, higher Cr alloys can replenish Cr at the reacting interface more readily, which increases the Cr mass loss rate but delays the inward progression of the depletion zone. Decreasing the grain size also results in a decreasing the depletion depth, though the reason is somewhat different (\cref{fig:grain-depth}). Since there are more fast diffusion paths, the depletion does not need to penetrate as deeply into the material. A similar effect was shown by Bhave et al.~\cite{bhave_effect_2025}.

In the closed system with a finite supply of moisture used in these simulations, the moisture content controls the total amount of mass loss but does not impact the mass loss rate. Since the Cr depletion along the GBs has not extended across the entire domain once the mass loss rate ends, the saturation is controlled by depletion of the reactive impurity inventory rather than by exhaustion of Cr along GBs. Thus, the moisture content directly controls how much Cr depletion takes place but not how fast it depletes. The Cr content in the alloy and the grain size control the mass loss rate but not the total mass loss. This is because they both contribute to how readily Cr is supplied to the corrosion front along the fast GB diffusion paths. The large impact of impurity content shown in our simulations is consistent with the findings of the experiments surveyed by Raiman and Lee \cite{raiman2018aggregation}

The present simulations represent a closed system in which the initial salt inventory is finite and no species enter or leave the computational domain, which is representative of static molten-salt exposure experiments conducted with a fixed salt volume~\cite{olson2009materials}. Consequently, reactive impurities are progressively consumed and the corrosion eventually stops. These conditions do not capture circulating molten-salt systems, where continuous salt transport and thermal gradients can redistribute dissolved corrosion products and sustain spatial variations in salt chemistry~\cite{kelleher2022thermal}. Other impurity conditions can be modeled in future work by changing the boundary conditions in the salt region of the domain.

In this work, we developed a coupled reaction-diffusion phase-field model of moisture-driven corrosion of Ni-Cr alloys in MgCl$_2$-NaCl molten salts and implemented it within the MOOSE framework. The model captures the co-evolution of salt impurity chemistry and alloy microstructure by coupling moisture transport, MgCl$_2$ and NaCl hydrolysis, reactive HCl generation, selective Cr dissolution, and corrosion-product formation. A 1D simulation demonstrated that moisture is rapidly consumed to generate HCl, which drives Cr chlorination until the reactive impurity is exhausted, at which point Cr mass loss saturates. Parametric 2D simulations were then performed under static, closed-system conditions with a finite initial moisture inventory to investigate the effects of salt composition, moisture concentration, alloy Cr content, and grain size on corrosion kinetics and GB Cr depletion.

Under fixed alloy composition and moisture concentration, varying the MgCl$_2$/NaCl ratio changed the final Cr mass loss by less than 0.2\% across all salt compositions considered. In a closed system with a finite moisture inventory, the relative abundance of MgCl$_2$ is therefore not the primary factor controlling corrosion extent. Instead, the final Cr mass loss and the Cr depletion depth are both governed primarily by the initial moisture concentration, increasing linearly with moisture content. This reflects the impurity-limited nature of the corrosion mechanism: the finite moisture inventory controls the total HCl that can be generated and, consequently, the total extent of Cr dissolution. These results are consistent with experimental observations that salt purity is the dominant factor controlling corrosion rates in molten chloride systems.

Increasing the alloy Cr content from Ni-7Cr to Ni-20Cr raised the Cr mass-loss rate by approximately a factor of four by providing a greater local supply of Cr at the alloy-salt interface. However, the final Cr mass loss remained largely insensitive to alloy composition under fixed moisture conditions, since the total corrosion extent is constrained by the reactive impurity inventory rather than by Cr availability. The Cr depletion depth along GBs showed the opposite trend, decreasing with increasing alloy Cr content: lower-Cr alloys contain a smaller Cr reservoir, so the depletion zone extends farther into the alloy as Cr near the interface is exhausted, whereas higher-Cr alloys replenish Cr at the reacting interface more readily, increasing the mass-loss rate while limiting the inward progression of the depletion zone.

Decreasing the average grain size from 15.5 to 5.5~$\mu$m produced a similar trade-off, increasing the Cr mass-loss rate from approximately 0.46 to 1.76~mg/cm$^2$/hr while decreasing the maximum Cr depletion depth from approximately 68 to 22~$\mu$m. The higher GB density in finer-grained microstructures provides more fast-diffusion pathways that supply Cr to the corrosion front more efficiently, so that a given amount of Cr dissolution is achieved over a shorter penetration distance. In all cases, the saturation of Cr mass loss was controlled by depletion of the finite reactive-impurity inventory rather than by exhaustion of Cr along the GB network, confirming that moisture content governs how much Cr depletion occurs while alloy Cr content and grain size govern how quickly and how deeply it occurs.

Future work should extend the model to open or flowing salt environments with a continuous moisture supply to determine how corrosion behavior evolves when the impurity inventory is not limiting. Additional improvements should include explicit Cr(II)/Cr(III) speciation, oxide chemistry, and activity-based salt thermodynamics to improve the fidelity of the salt description. Anisotropic GB properties should also be incorporated, given experimental evidence that corrosion varies with GB character. Finally, 3D simulations should be carried out to obtain quantitative mass-loss predictions in polycrystalline domains, since 2D simulations are known to underpredict mass-loss rates relative to 3D.

\section{Methods}\label{sec:model}
We propose a modified electrochemical PF model to investigate impurity driven corrosion of Ni-Cr alloys in molten MgCl$_2$-NaCl. The formulation is based on the electrochemical PF framework of Bhave et al.~\cite{bhave2023electrochemical}, in which impurities driving corrosion are always assumed to be present. In the present model, we relax this assumption by allowing the impurity chemistry and resulting corrosion driving force to evolve within the molten salt. The modified framework couples alloy composition, salt chemistry, electrochemical driving forces, species transport, and microstructural evolution. The PF model, included reactions, numerical implementation, and simulation setup are described in the following sections.

\subsection{Phase Field Model}\label{sec:pf}
The PF corrosion model represents the microstructure with continuous variable fields. $\eta_s$ represents the molten salt phase and $\eta_{mk}$ represents the $k$th grain in the metal phase. $\eta_i$, where $i=s$ or $mk$, equals 1 in the corresponding phase or grain, equals 0 in all other phases or grains, and is between 0 and 1 across the interfaces. The model is formulated within a grand potential (GP) framework, using chemical potentials rather than concentrations as the independent variables~\cite{plapp2011unified,choudhury2015method,aagesen2018grand,chatterjee2021grand}. The GP framework decouples the interface width from the interfacial energy, providing numerical flexibility while maintaining thermodynamic consistency~\cite{kubendran2020grand, biswas2022solidification, zhang2025nonequilibrium}. We assume that all GBs have the same properties, to simplify the model. Anisotropic GB properties will be considered in future work. We also assume all salt-alloy interfaces have the same properties.

The electrochemical PF system is described using the Cahn-Hilliard equation for the evolution of conserved chemical components and the Allen-Cahn equation for the evolution of nonconserved order parameters~\cite{aagesen2018grand,bhave2023electrochemical}. For each conserved chemical species $i$, the temporal evolution is given by
\begin{equation}
\frac{\partial c_i}{\partial t}
=
\nabla \cdot
\left[
M_i
\nabla
\left(
\frac{\delta F}{\delta c_i}
\right)
\right],
\label{eq:cahn_hilliard}
\end{equation}
where $c_i$ is the concentration of component $i$, $M_i$ is the chemical mobility, and $F$ is the total free energy of the system. The concentration is related to the atomic fraction $x_i$ by
\begin{equation}
c_i=\frac{x_i}{V_a},
\label{eq:concentration_atomic_fraction}
\end{equation}
where $V_a$ is the atomic volume. The total free energy of the electrochemical PF system is defined as
\begin{equation}
F
=
\int_V
\left(
f_{\mathrm{chem}}
+
f_{\mathrm{interface}}
+
f_{\mathrm{elec}}
\right)dV,
\label{eq:total_free_energy}
\end{equation}
where $f_{\mathrm{chem}}$, $f_{\mathrm{interface}}$, and $f_{\mathrm{elec}}$ are the chemical, interfacial, and electrical free energy densities, respectively, and $V$ is the simulation domain. Following Aagesen et al.~\cite{aagesen2018grand} and Bhave et al.~\cite{bhave2023electrochemical}, the GP functional is obtained by applying a Legendre transformation to \cref{eq:total_free_energy},
\begin{equation}
\Omega
=
\int_V
\left(
\omega_{\mathrm{chem}}
+
\omega_{\mathrm{interface}}
+
\omega_{\mathrm{elec}}
\right)dV,
\label{eq:grand_potential}
\end{equation}
where $\omega_{\mathrm{chem}}$, $\omega_{\mathrm{int}}$, and $\omega_{\mathrm{elec}}$ are the chemical, interface, and electrical GP density contributions, respectively. For the metal and molten-salt phases, represented by $\theta=m$ or $s$, respectively, the phase specific GP density is defined as~\cite{aagesen2018grand,bhave2023electrochemical}
\begin{equation}
\omega^\theta
=
f^\theta
-
\sum_{k=1}^{n-1}
\tilde{\mu}_k c_k^\theta,
\label{eq:phase_gp_density}
\end{equation}
where $f^\theta$ is the chemical free energy density of phase $\theta$, $c_k^\theta$ is the concentration of component $k$ in phase $\theta$, and $\tilde{\mu}_k$ is the corresponding independent chemical potential, with the phase concentration obtained from the GP density as $c_k^\theta=-\partial\omega^\theta/\partial\tilde{\mu}_k$.
The chemical free energy density of the metal phase is represented using the ideal solution approximation as
\begin{align}
f_m
 = &
\frac{1}{V_a}
\Bigg[
\sum_i G_i^{m} x^m_i
+
G_v^0
\left(
1-\sum_i x^m_i
\right) \nonumber \\
& +
k_B T
\left(
\sum_i x^m_i \ln x^m_i
+
\left(1-\sum_i x^m_i\right)
\ln\left(1-\sum_i x^m_i\right)
\right)
\Bigg],
\qquad
\end{align}
where $x_i^m$ is the atomic fraction of constituent $i$ in the metal phase, $i=$ Ni or Cr, $G_i^{0,m}$ is the corresponding Gibbs energy on the FCC Ni lattice, and \(G_v^0\) is the Gibbs free energy of vacancy formation obtained from~\cite{gong2018temperature}. The formation energy of Ni on the FCC lattice is obtained from the SGTE unary database reported by Dinsdale~\cite{dinsdale1991sgte}, while the thermodynamic parameters associated with Cr and the vacant lattice state are obtained following Bhave et al.~\cite{bhave2023electrochemical}. The expressions for the Gibbs free energy and additional
details are provided in Supplementary Note~2.
The concentrations of the independent metal components are expressed in terms of their chemical potentials  as $c_i^m=(1/V_a)\left[A_i/\left(1+\sum_j A_j\right)\right]$, where $i=$ Ni or Cr, and $A_{\mathrm{Ni}}$ and $A_{\mathrm{Cr}}$ are functions of the corresponding chemical potentials, defined by $A_{\mathrm{Ni}}=\exp\left[\left(\tilde{\mu}_{\mathrm{Ni}}-(G_{\mathrm{Ni}}^0-G_v^0)\right)/(k_BT)\right]$ and $A_{\mathrm{Cr}}=\exp\left[\left(\tilde{\mu}_{\mathrm{Cr}}-(G_{\mathrm{Cr/Ni}}^0-G_v^0)\right)/(k_BT)\right]$, respectively~\cite{bhave2023electrochemical}.
The corresponding metal phase GP density is defined as
\begin{equation}
\omega_m
=
\frac{1}{V_a}
\left[
G_v^0
-
k_BT
\ln
\left(
1+\sum_i A_i
\right)
\right],
\label{eq:metal_gp}
\end{equation}
The metal phase susceptibilities are obtained from the derivatives of the species concentrations with respect to their corresponding chemical potentials as $\chi_i^m=\partial c_i^m/\partial\tilde{\mu}_i$~\cite{bhave2023electrochemical}.

In the molten-salt phase, the chemical free energy density is approximated using the dilute solution form:
\begin{equation}
f_s
=
\frac{1}{V_a}
\left[
\sum_i G_i^{0,s} x_i^s
+
k_B T
\sum_i x_i^s \ln x_i^s
\right],
\label{eq:salt_free_energy}
\end{equation}
where $x_i^s$ is the atomic fraction of species $i$ in the molten-salt phase and $G_i^{0,s}$ is the corresponding reference free energy, with $i=\mathrm{H_2O},\,\mathrm{HCl},\,\mathrm{MgCl_2},\,\mathrm{NaCl}$ or CrCl$_3$. The concentrations of the molten-salt species and the corresponding salt phase GP density are expressed in terms of their chemical potentials as
\begin{align}
c_i^s
& =
\frac{1}{V_a}
\exp
\left[
\frac{
\tilde{\mu}_i-G_i^{0,s}-k_BT
}
{k_BT}
\right],
\label{eq:salt_concentration}\\
\omega_s
& =
-\frac{k_BT}{V_a}
\ln
\left[
1+
\sum_i
\exp
\left(
\frac{
\tilde{\mu}_i-G_i^{0,s}-k_BT
}
{k_BT}
\right)
\right].
\label{eq:salt_gp}
\end{align}

The chemical GP density throughout the domain is obtained by interpolating the metal and molten-salt phase GP densities as
\begin{equation}
\omega_{\mathrm{chem}}
=
h_m\omega_m
+
h_s\omega_s,
\label{eq:chemical_gp}
\end{equation}
where $h_m$ and $h_s$ are the switching functions associated with the metal and molten-salt phases, respectively. We define them as~\cite{bhave2023electrochemical}
\begin{equation}
h_i
=
0.5
-
0.5\tanh
\left[
2\pi
\left(
\frac{\eta_i-0.5}{\delta_{\mathrm{int}}}
\right)
\right],
\label{eq:h_switch}
\end{equation}
where $i=m$ or $s$ and $\delta_{\mathrm{int}}$ controls the sharpness of the transition across the diffuse alloy-salt interface.

The energetic contributions associated with the alloy-salt interface and the GBs within the polycrystalline alloy are represented by the interface GP density, defined as
\begin{equation}
\omega_{\mathrm{interface}}
=
m f_0
+
\frac{\kappa}{2} \left(
\left|\nabla \eta_s\right|^2
+
\sum_{k=1}^{p_m}
\left|\nabla \eta_{mk}\right|^2 \right),
\label{eq:interfacial_grand_potential}
\end{equation}
where \(p_m\) is the total number of alloy grain order parameters, $m$ is the barrier height, and \(\kappa\) is the gradient energy coefficient. We define the multiwell barrier function, \(f_0\), as
\begin{align}
f_0
={}&
\left(
\frac{\eta_s^4}{4}
-
\frac{\eta_s^2}{2}
\right)
+
\sum_{k=1}^{p_m}
\left(
\frac{\eta_{mk}^4}{4}
-
\frac{\eta_{mk}^2}{2}
\right)
\nonumber
\\
&+
\gamma_s\,\sum_{k=1}^{p_m}
\eta_s^2\eta_{mk}^2
+
\gamma_{gb}\,\sum_{k=1}^{p_m}
\sum_{\alpha=1}^{p_m}
\eta_{mk}^2\eta_{m\alpha}^2
+
\frac{1}{4},
\label{eq:multiwell_barrier}
\end{align}
where $\gamma_s$ and $\gamma_{gb}$ are coefficients that define the shape of the interfaces and the GB and surface contact angles. We use $\gamma_s = \gamma_{gb} = 3/2$ to make the interfaces symmetric and to give semi-dihedral contact angles of 60$^\circ$ \cite{aagesen2018grand}. The first two terms define the stable minima corresponding to
the molten salt phase and the individual alloy grains, whereas the
coupling terms penalize overlap between the salt and metal order
parameters and between different alloy grain order parameters~\cite{ravash2017three}.
 
The barrier height and gradient energy coefficient are related to the alloy-salt interfacial energy, $\sigma_s$, and the interface width, $l$, according to~\cite{moelans2008introduction}
\begin{align}
m &= \frac{6\sigma_s}{l},
\label{eq:barrier_height}\\
\kappa & = \frac{3\sigma_s l}{4}.
\label{eq:salt_gradient_coefficient}
\end{align}

The electrical energy density contribution accounts for the interaction between charged species and the local electric potential. We define the electrical energy density as
\begin{equation}
f_{\mathrm{elec}}
=
\mathcal{F}
\sum_i z_i c_i \phi,
\label{eq:electrostatic_energy}
\end{equation}
where \(\mathcal{F}\) is Faraday's constant, \(z_i\) is the charge of species \(i\), \(\phi\) is the electric potential, and \(i\) denotes the charged species included in the electrochemical model. We obtain the electrochemical potential by the variational derivative of the electrochemical free energy with respect to concentration define as
\begin{equation}
\frac{\delta F}{\delta c_i}
=
\overline{\mu}_i
=
\mu_i
+
z_i \mathcal{F} \phi.
\label{eq:electrochemical_potential_relation}
\end{equation}

The electrical GP density is obtained by applying a Legendre transform to the electrical free energy density,
\begin{equation}
\omega_{\mathrm{elec}}
=
f_{\mathrm{elec}}
-
\sum_i
c_i
\frac{\partial f_{\mathrm{elec}}}{\partial c_i}
=
0.
\label{eq:electrical_grand_potential}
\end{equation}
The gradient of the electrochemical potential is therefore $\nabla \overline{\mu}_i=\nabla \mu_i+z_i\mathcal{F}\nabla\phi$.
We substitute the gradient of the electrochemical potential into the conservation equation defined in \cref{eq:cahn_hilliard} and obtain
\begin{equation}
\frac{\partial c_i}{\partial t}
=
\nabla \cdot
\left[
M_i
\left(
\nabla \mu_i
+
z_i \mathcal{F} \nabla \phi
\right)
\right].
\label{eq:species_electrochemical_transport}
\end{equation}

In the GP formulation, the concentration of component $i$ depends on its chemical potential and the PF order parameters, such that $c_i=c_i(\tilde{\mu}_i,\{\eta_j\})$. Applying the chain rule gives
\begin{equation}
\frac{\partial c_i}{\partial t}
=
\chi_i
\frac{\partial \mu_i}{\partial t}
+
\sum_j
\frac{\partial c_i}{\partial \eta_j}
\frac{\partial \eta_j}{\partial t}.
\label{eq:rho_time_gp}
\end{equation}
Equating \cref{eq:species_electrochemical_transport} with \cref{eq:rho_time_gp} and rearranging for the chemical potential time derivative gives
\begin{equation}
\chi_i
\frac{\partial \mu_i}{\partial t}
+
\sum_j
\frac{\partial c_i}{\partial \eta_j}
\frac{\partial \eta_j}{\partial t}
=
\nabla\cdot
\left(
M_i\nabla\mu_i
\right)
+
\nabla\cdot
\left(
\overline{M}_i\nabla\phi
\right),
\label{eq:gp_transport_combined}
\end{equation}
where the electrochemical mobility is defined as $\overline{M}_i=z_iFM_i$.
We can write \cref{eq:gp_transport_combined} as the governing chemical potential evolution equation as

\begin{equation}
\frac{\partial \mu_i}{\partial t}
=
\frac{1}{\chi_i}
\left[
\nabla\cdot
\left(
M_i\nabla\mu_i
\right)
+
\nabla\cdot
\left(
\overline{M}_i\nabla\phi
\right)
-
\sum_j
\frac{\partial c_i}{\partial \eta_j}
\frac{\partial \eta_j}{\partial t}
\right].
\label{eq:chemical_potential_evolution}
\end{equation}

In electrochemical systems, charge separation typically occurs over sub-nanometer length scales. Explicitly resolving the electric double layer (EDL) that forms at the alloy-salt interface would therefore require solving the Poisson equation over a very small length scale, which is computationally expensive for mesoscale simulations~\cite{guyer2004phase,cogswell2015quantitative}. To avoid explicitly resolving the EDL, we assume local charge neutrality and enforce charge conservation using the conserved current condition \cite{bhave2023electrochemical},
 
\begin{equation}
\sum_k \nabla \cdot z_k \mathcal{F} \mathbf{J}_k
=
-\nabla \cdot \mathbf{i},
\label{eq:ccc_general}
\end{equation}
where $\mathbf{J}_k=M_k\nabla\mu_k+\overline{M}_k\nabla\phi$ is the flux of charged species $k$ and $\mathbf{i}$ is the electrical current. The electrical current associated with electron transport in the metal is written as $\mathbf{i}=z_e\mathcal{F}\overline{M}_e\nabla\phi$, where $\overline{M}_e$ is the electron mobility. The electron mobility is related to the electrical conductivity, $S_e$, by $\overline{M}_e=S_eV_a/(2e)$, where $e$ is the elementary charge. We assume that the electrical conductivity of the molten salt is zero, and charge transfer takes place through ionic conduction. Substituting the charged component fluxes and electric current into \cref{eq:ccc_general} gives the governing equation for the electric potential,
 
\begin{equation}
\nabla \cdot
\left(
\sum_k
\overline{M}_k \nabla \mu_k
\right)
=
-\nabla \cdot
\left[
\left(
\sum_k z_k \overline{M}_k
+
z_e \overline{M}_e
\right)
\nabla \phi
\right].
\label{eq:ccc}
\end{equation}
This equation is solved for the electric potential, $\phi$. The left-hand side represents current contributions arising from chemical potential gradients of the charged components, whereas the right-hand side represents contributions driven by the electric potential gradient.

The mobility of component $i$ is determined by its local diffusivity and thermodynamic susceptibility and is define as
\begin{equation}
M_i
=
D_i\chi_i,
\label{eq:mobility}
\end{equation}
where $D_i$ is the effective diffusivity of component $i$, which accounts for transport through the bulk metal, GBs, and molten salt. It is defined as
\begin{equation}
D_i
=
h_m
\left[
D_i^b
+
h_{\mathrm{gb}}
\left(
D_i^{\mathrm{gb}}-D_i^b
\right)
\left(
\frac{d_{\mathrm{gb}}}{l}
\right)
\right]
+
h_s D_i^s,
\label{eq:effective_diffusivity}
\end{equation}
where $D_i^b$, $D_i^{\mathrm{gb}}$, and $D_i^s$ are the diffusivities of component $i$ in the bulk metal, GB, and molten-salt regions, respectively, the function $h_{\mathrm{gb}}$ identifies the GB region within the metal, and $d_{\mathrm{gb}}$ is the realistic GB width. The GB switching function is defined as $h_{\mathrm{gb}}=0.5\left[1-\tanh\left(\pi\left(\sum_{k=1}^{p_m}\eta_{m,k}^{2}-b\right)/(\sqrt{2}\delta_{\mathrm{gb}})\right)\right]$, where $b$ controls the position of the transition and $\delta_{\mathrm{gb}}$ controls its sharpness. The function takes its largest value within the GB region and decreases toward the grain interior.

The temporal evolution of the nonconserved order parameters representing the molten-salt phase and the individual alloy grains is governed by the Allen-Cahn equation defined as
\begin{equation}
\frac{\partial \eta_j}{\partial t}
=
-L_j
\frac{d\Omega}{d\eta_j},
\label{eq:allen_cahn}
\end{equation}
where $j=s$ or $mk$, $L$ is the order parameter mobility, and $d\Omega/d\eta_j$ is the thermodynamic driving force obtained from the GP functional. The value of the mobility varies depending on whether the interface is a GB or a alloy-salt interface according to 
\begin{equation}
    L = L_s (1-h_{gb}) + L_{gb} h_{gb},
\end{equation}
where $L_s$ is the order parameter mobility for the alloy-salt interface and $L_{gb}$ for GBs. 
The interface order parameter mobility is defined using a linearized Butler Volmer relationship defined as
\begin{equation}
L_s
=
\frac{i_0\delta_{\mathrm{int}}}
{\pi n \mathcal{F} k_B T l}
V_a^2,
\label{eq:allen_cahn_mobility}
\end{equation}
where $i_0$ is the exchange current density and $\delta_{\mathrm{int}}$ is the diffusion width parameter controlling the interfacial transition~\cite{bhave2023electrochemical}. The GB order parameter mobility is obtained from the GB mobility $M_{gb}$ according to
\begin{equation}
    L_{gb} = \frac{4}{3} \frac{M_{gb}}{l}.
\end{equation}
However, in this work we are focusing on the impact of GB on corrosion, rather than the interaction between corrosion and grain coarsening. Therefore, we assume that $L_{gb} = L_s$, such that GBs do not migrate substantially during the simulations. 

\subsection{Reactions}\label{sec:reactions}
Although the kinetic equations described in \nameref{sec:pf} section govern the diffusion and evolution of the conserved and nonconserved variables, additional source terms are required to represent the chemical reactions associated with impurity-driven corrosion. These source terms account for the local production and consumption of reactive salt and alloy species during
moisture-assisted hydrolysis and Cr chlorination. The reaction framework
therefore couples moisture-derived chloride chemistry with the
preferential dissolution of Cr from Ni-Cr alloys exposed to
\(\mathrm{MgCl_2\!-\!NaCl}\) molten salt.

Residual moisture reacts with \(\mathrm{MgCl_2}\) through hydrolysis, producing \(\mathrm{HCl}\) as a corrosive reaction product. The generated \(\mathrm{HCl}\) acts as the principal reactive impurity, shifts the salt toward more oxidizing conditions, and promotes the preferential dissolution of Cr from the alloy~\cite{hao2025corrosion,lei2024corrosion}. In the present model, this impurity assisted corrosion process is represented by a sequence of effective reaction pathways. The first pathway describes the moisture induced hydrolysis of \(\mathrm{MgCl_2}\), defined as
\begin{equation}
\mathrm{MgCl_2}^{s} + \mathrm{H_2O}^{s}
\rightleftharpoons
\mathrm{MgOHCl}^{s} + \mathrm{HCl}^{s}, 
\label{eq:mgcl2_reac}
\end{equation}
where the superscript $s$ denotes the molten salt phase. In the present effective reaction model, MgOHCl is not treated as an independent transported species. Instead, \cref{eq:mgcl2_reac} is used to represent the net consumption of MgCl$_2$ and H$_2$O and the corresponding production of HCl. Accordingly, the effective rate of moisture-assisted HCl generation is defined as:
\begin{equation}
R_1
=
k_{1\mathrm{f}}\,c_{\mathrm{MgCl_2}}c_{\mathrm{H_2O}}
-
k_{1\mathrm{b}}\,c_{\mathrm{HCl}}^{2},
\label{eq:mgcl2_rec}
\end{equation}
where \(R_1\) is the net hydrolysis rate, \(k_{1\mathrm{f}}\) and \(k_{1\mathrm{b}}\) are the forward and backward rate constants, respectively, and \(c_i\) denotes the concentration of species \(i\). In the GP formulation, \(c_i\) is not treated as an independent primary variable; rather, it is evaluated from the chemical potential dependent thermodynamic relations in Eq~\ref{eq:reacting_species_chemical_potential} and then used to compute the local reaction rates.

The forward (positive) term in \cref{eq:mgcl2_rec} represents the consumption of \(\mathrm{MgCl_2}\) and \(\mathrm{H_2O}\) and the corresponding production of \(\mathrm{HCl}\). Because \(\mathrm{MgOHCl}\) is not included as an independently transported species, the reverse pathway is represented by an effective recombination term proportional to \(c_{\mathrm{HCl}}^{2}\). This term accounts for the tendency of the hydrolysis reaction to shift toward the reactants as the local \(\mathrm{HCl}\) concentration increases. In addition to \(\mathrm{MgCl_2}\) hydrolysis, a weaker moisture assisted pathway associated with \(\mathrm{NaCl}\) is included to represent supplementary \(\mathrm{HCl}\) generation in the mixed \(\mathrm{NaCl\!-\!MgCl_2}\) salt. The corresponding reaction is therefore defined as:
\begin{equation}
\mathrm{NaCl}^{s}+\mathrm{H_2O}^{s}\rightarrow\mathrm{NaOH}^{s}+
\mathrm{HCl}^{s}.
\label{eq:nacl_reac}
\end{equation}

As with \(\mathrm{MgOHCl}\), \(\mathrm{NaOH}\) is also not included as an independently
transported species. Instead, Eq.~\eqref{eq:nacl_reac} represents the
effective net consumption of \(\mathrm{NaCl}\) and \(\mathrm{H_2O}\),
together with the corresponding production of \(\mathrm{HCl}\). The
reaction rate associated with this pathway is expressed as
\begin{equation}
R_2
=
k_{2\mathrm{f}}\,
c_{\mathrm{NaCl}}
c_{\mathrm{H_2O}},
\label{eq:R2_nacl_hydrolysis}
\end{equation}
where \(k_{2\mathrm{f}}\) is the forward rate constant for the effective
moisture-assisted hydrolysis of \(\mathrm{NaCl}\). Because
\(\mathrm{MgCl_2}\) is more hygroscopic than \(\mathrm{NaCl}\)
~\cite{hao2025corrosion}, this pathway is assigned a lower forward rate
constant than the corresponding \(\mathrm{MgCl_2}\) hydrolysis reaction.
This treatment accounts for the contribution of \(\mathrm{NaCl}\) to
moisture-derived \(\mathrm{HCl}\) generation while preserving
\(\mathrm{MgCl_2}\) hydrolysis as the dominant reaction pathway in the
mixed molten salt.

The HCl generated through MgCl$_2$ and NaCl hydrolysis then participates in the corrosion reaction at the alloy-salt interface, where it promotes selective Cr dissolution from the Ni-Cr alloy. 
The principal corrosion reaction is the chlorination of Cr by $\mathrm{HCl}$ defined as
\begin{equation}
2\mathrm{Cr}^{m}+6\mathrm{HCl}^{s}
\rightleftharpoons
2\mathrm{CrCl_3}^{s}+3\mathrm{H_2},
\label{eq:cr_chlorination}
\end{equation}
where the superscript $m$ denotes the metallic phase.
This reaction describes the selective Cr dissolution from the alloy and stabilization of dissolved Cr as $\mathrm{CrCl_3}$ in the molten salt. 
We express the corresponding effective rate expression for Cr chlorination as
\begin{equation}
R_3
=
k_{3\mathrm{f}}\,
c_{\mathrm{Cr}}
c_{\mathrm{HCl}}
-
k_{3\mathrm{b}}\,
c_{\mathrm{CrCl_3}},
\label{eq:cr_chlorination_rate}
\end{equation}
where \(k_{3\mathrm{f}}\) and \(k_{3,\mathrm{b}}\) are the forward and backward rate constants, respectively. The forward term represents HCl-assisted Cr consumption at the alloy-salt interface, while the reverse term represents the effective recombination tendency associated with the CrCl$_3$ product. Note that the rate law in Eq.~\eqref{eq:cr_chlorination_rate} is treated as an effective reaction rate rather than an elementary mass-action expression. Therefore, the stoichiometric coefficients in Eq.~\eqref{eq:cr_chlorination} are not used as kinetic reaction orders but are instead applied through the species source terms for Cr, HCl, and CrCl$_3$.
The reaction rates defined above are incorporated into the governing
species transport equations as local volumetric source terms. For each
species \(i\), the net source term is obtained from the stoichiometric
contributions of all reactions according to
\begin{equation}
S_i
=
\sum_r \nu_{ir} R_r,
\label{eq:general_species_source}
\end{equation}
where $R_r$ is the rate of reaction $r$, and $\nu_{ir}$ is the stoichiometric coefficient, taken as positive for production and negative for consumption. Adding the net source term $S_i$ to the conserved species evolution and applying the chain rule gives the chemical potential evolution equation for reacting species $i$ as
\begin{equation}
\frac{\partial \mu_i}{\partial t}
=
\frac{1}{\chi_i}
\left[
\nabla\cdot
\left(
M_i\nabla\mu_i
\right)
+
S_i
-
\sum_j
\frac{\partial c_i}{\partial\eta_j}
\frac{\partial\eta_j}{\partial t}
\right].
\label{eq:reacting_species_chemical_potential}
\end{equation}
The detailed derivation of \cref{eq:reacting_species_chemical_potential}
is provided in Supplementary Note~3.
The last term in \cref{eq:reacting_species_chemical_potential} accounts for changes in the local concentration associated with the evolution of the PF order parameters. 

The resultant form of $S_i$ added to \ref{eq:reacting_species_chemical_potential} varies with species, according to
\begin{subequations}
\label{eq:species_source_terms}
\begin{align}
S_{\mathrm{MgCl_2}} &= -R_1, \\
S_{\mathrm{NaCl}}    &= -R_2, \\
S_{\mathrm{H_2O}}    &= -R_1 - R_2, \\
S_{\mathrm{HCl}}     &= R_1 + R_2 - 3R_3, \\
S_{\mathrm{Cr}}      &= -R_3, \\
S_{\mathrm{CrCl_3}}  &= R_3.
\end{align}
\end{subequations}
where, \(R_1\) and \(R_2\) represent the effective moisture-assisted
hydrolysis pathways associated with \(\mathrm{MgCl_2}\) and
\(\mathrm{NaCl}\), respectively, and \(R_3\) represents the
HCl-driven chlorination and dissolution of Cr. The 3 multiplied by $R_3$ in the $S_{\mathrm{HCl}}$ term accounts for the consumption of
three moles of \(\mathrm{HCl}\) for each mole of Cr converted to
\(\mathrm{CrCl_3}\). These source terms preserve the prescribed reaction
stoichiometry and provide the local coupling among moisture-derived salt
chemistry, \(\mathrm{HCl}\) generation, selective Cr dissolution, and
dissolved corrosion-product formation.

\subsection{Numerical Implementation}\label{sec:sim details}
All governing equations are implemented in the finite element based MOOSE framework~\cite{gaston2009moose} with implicit time integration. The evolution of chemical potential of species is obtained by solving \cref{eq:chemical_potential_evolution,eq:reacting_species_chemical_potential}. The electric potential is obtained by solving \cref{eq:ccc}. The evolution of the order parameters of the metal grains and salt phase is solved by \cref{eq:allen_cahn_mobility}. The resulting nonlinear system is solved using a preconditioned Jacobian-free Newton-Krylov method~\cite{mavriplis2002assessment,pernice2001multigrid, knoll2004jacobian}, with a second-order backward differentiation for temporal integration. 

\subsection{Simulation Setup and Parameters} \label{parameters}
The corrosion simulations are performed in both 1D and 2D domains, with the alloy-salt interface oriented normal to the $x$-direction in each case. For the 1D simulations, the alloy and molten salt are assumed to be uniform in the $y$- and $z$-directions. The computational domain extends $160~\mu\mathrm{m}$ along the $x$-direction and consists of a $150~\mu\mathrm{m}$-thick alloy region and a $10~\mu\mathrm{m}$-thick molten-salt region. The 1D simulations employ a diffuse interfacial width of $0.5~\mu\mathrm{m}$ and a uniform element size of approximately $0.071~\mu\mathrm{m}$, providing seven elements across the diffuse interface.

\begin{figure}[tbp]
\centering
\includegraphics[width=0.55\linewidth]{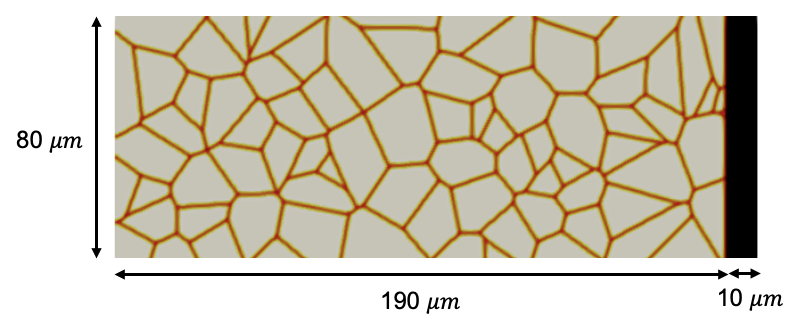}
\caption{Initial 2D domain showing the alloy grain structure with 80 grains and salt region. The alloy region contains the initialized grain structure and GBs, where the grains are shown in gray, the GBs in red, and the salt in black.}
\label{fig:initial-80-grain-alloy-microstructure}
\end{figure}

For the 2D simulations, the system is assumed to be uniform in the $z$-direction. The computational domain measures $200~\mu\mathrm{m}\times80~\mu\mathrm{m}$, with $190~\mu\mathrm{m}$ corresponding to the alloy region and the remaining $10~\mu\mathrm{m}$ corresponding to the molten-salt region along the $x$-direction, as shown in \cref{fig:initial-80-grain-alloy-microstructure}. An interface width of $l=0.5~\mu\mathrm{m}$ is adopted, and the domain is discretized using a $600\times240$ element mesh, corresponding to an element size of approximately $0.333~\mu\mathrm{m}$.

The simulations employ the MOOSE adaptive timestepping scheme with an initial time step of $1\times10^{-9}$~s and a maximum time step of $1\times10^{4}$~s. The time step is adjusted based on nonlinear convergence using a target of 9 iterations and an iteration window of 2, with growth and cutback factors of 1.1 and 0.8, respectively. This enables small time steps during rapid initial evolution and larger steps during slower long-term corrosion.

Zero-flux boundary conditions are applied to all conserved fields and non-conserved phase and grain order parameters at the external boundaries. These conditions represent a static, closed salt environment with a finite initial impurity content, in which no additional moisture or corrosion products enter or leave the computational domain.

All simulations assume a temperature $T=973$ K. The material properties and simulation parameters used in this work are summarized in Table~\ref{tab:mat_param}, with references provided where applicable. 
 \begin{table}[tbp]
\captionsetup{
    justification=raggedright,
    singlelinecheck=false,
    font=footnotesize,
    labelfont=bf,
    textfont=normalfont
}
\caption{Material property values used for the Ni-Cr/MgCl$_2$-NaCl molten salt system. The reference of the source of the value is given when applicable.}
\label{tab:mat_param}
\centering
\footnotesize

\begin{tabular}{llll}
\toprule
Description & Variable & Value & Reference \\
\midrule

Boltzmann constant & $k_B$ & $8.617\times10^{-5}~\mathrm{eV/K}$ & \cite{tiesinga2021codata} \\
Gas constant & \(R\) & $8.314~\mathrm{J/(mol\,K)}$ & \cite{tiesinga2021codata} \\
Faraday constant & \(\mathcal{F}\) & $96485.33~\mathrm{C/mol}$ & \cite{tiesinga2021codata} \\
Ni bulk diffusion coefficient & $D_{\mathrm{Ni}}^{bulk}$ &
$1.765\times10^{-7}~\mathrm{\mu m^2/s}$ &
\cite{wazzan1965lattice} \\
Ni grain-boundary diffusion coefficient & $D_{\mathrm{Ni}}^{gb}$ & $4.690~\mu\mathrm{m}^{2}/\mathrm{s}$ & \cite{chen2003volume} \\
Cr bulk diffusion coefficient & $D_{\mathrm{Cr}}^{b}$ &
$2.090\times10^{-7}~\mathrm{\mu m^2/s}$ &
\cite{wazzan1965lattice} \\
Cr grain-boundary diffusion coefficient & $D_{\mathrm{Cr}}^{\mathrm{gb}}$ &
$1.421~\mu\mathrm{m}^{2}/\mathrm{s}$ &
\cite{chen2003volume} \\
Temperature 
& $T$ 
& $973~\mathrm{K}$ 
& \cite{zheng2015corrosion} \\

GB width 
& $d_{gb}$ 
& $5\times10^{-4}~\mu\mathrm{m}$ 
& \cite{bhave2023electrochemical} \\

Atomic volume 
& $V_a$ 
& $1.113\times10^{-11}~\mu\mathrm{m}^{3}/\mathrm{atom}$ 
& \cite{zheng2015corrosion} \\

Vacancy formation energy 
& $G_v^{0}$ 
& $1.56 - 3.3k_BT~\mathrm{eV/atom}$ 
& \cite{gong2018temperature} \\

Electrode potential 
& $E_{\mathrm{Ni}/\mathrm{Ni}^{2+}}^{0}$ 
& $0.473~\mathrm{V}$ 
& \cite{baes1974chemistry} \\

Electrode potential 
& $E_{\mathrm{Cr}/\mathrm{Cr}^{2+}}^{0}$ 
& $-0.39~\mathrm{V}$ 
& \cite{baes1974chemistry} \\

Standard chloride redox potential 
& \(E^0_{\mathrm{Cl_2/Cl^-}}\) 
& \(1.396~\mathrm{V}\) 
& \cite{standard_redox_table} \\

Reference potential offset 
& \(\Delta E_{\mathrm{Cl}}\) 
& \(0.489~\mathrm{V}\) 
&  \\

Effective chloride base potential 
& \(E_{\mathrm{Cl,base}}\) 
& \(1.885~\mathrm{V}\) 
&  \\
Exchange current density 
& $i_0$ 
& $5.7~\mathrm{A/m^2}$ 
& \cite{wu2017exchange} \\
Interface energy & \(\sigma_s\) & $\num{1.493e7}~\mathrm{eV}/\mu\mathrm{m}^2$ & \cite{haremski2021thermal} \\
Electrical conductivity 
& $S_e(T=973~\mathrm{K})$ 
& $5.24\times10^{-1}~\mathrm{S}/\mu\mathrm{m}$ 
& \cite{serway1999college} \\
\bottomrule
 \end{tabular}
 \end{table}
The effective chloride base potential listed in Table~\ref{tab:mat_param} is defined as $E_{\mathrm{Cl,base}}=E^0_{\mathrm{Cl}}+\Delta E_{\mathrm{Cl}}$, where $\Delta E_{\mathrm{Cl}}=0.489~\mathrm{V}$ preserves the reference offset convention used in the electrochemical free energy formulation. 

\begin{table}[tbp]
\captionsetup{
justification=raggedright,
singlelinecheck=false,
font=footnotesize,
labelfont=bf,
textfont=normalfont
}
\caption{Effective reaction rate parameters used in the impurity driven corrosion model.}
\label{tab:reaction_parameters}
\centering
\footnotesize
\begin{tabular}{lll}
\toprule
Description & Variable & Value ($\mathrm{s^{-1}}$) \\
\midrule
Forward rate constant for MgCl$_2$ hydrolysis
& $k_{1f}$
& $\num{1.0e0}$
 \\
Backward rate constant for MgCl$_2$ hydrolysis
& $k_{1 b}$
& 0.0
 \\
Forward rate constant for NaCl hydrolysis
& $k_{2 f}$
& \(\num{1.0e-3}\)\\

Forward rate constant for Cr chlorination by HCl
& $k_{3 f}$
& \(\num{1.0e5}\)\\

Backward rate constant for Cr chlorination by HCl
& $k_{3 b}$
& 0.0\\
\bottomrule
\end{tabular}
\end{table}

The effective reaction rate constants used in Eqs.~\eqref{eq:mgcl2_reac}-\eqref{eq:cr_chlorination_rate} are listed in Table~\ref{tab:reaction_parameters}. Experimentally determined kinetic rate constants for the reactions considered here under the relevant molten-salt conditions are not available in the literature. Therefore, the reaction rate constants listed in Table~\ref{tab:reaction_parameters} are treated as effective kinetic parameters that establish the relative timescales of the reactions included in the model rather than as experimentally-measured elementary rate constants. The MgCl$_2$ hydrolysis rate constant, $k_{1f}$, is used as the reference kinetic scale, while the smaller value of $k_{2f}$ represents the comparatively weaker NaCl hydrolysis reaction. A relatively large value of $k_{3f}$ is prescribed so that Cr chlorination proceeds rapidly once HCl becomes locally available and does not become the rate limiting step in the corrosion process. Under these conditions, the long time corrosion response is governed primarily by the availability of moisture-derived reactive species and Cr transport toward the reacting interface. To evaluate the influence of the assumed reaction kinetics on the predicted corrosion behavior, sensitivity analyses of the reaction rate constants were conducted, with the results presented in Supplementary Note~1.

\section{Data availability}
The data that support the findings of this study are available from the corresponding author upon reasonable request.

\section*{Code Availability}

The phase-field simulations presented in this study were performed using the open-source Multiphysics Object-Oriented Simulation Environment (MOOSE). The model input files and associated computational scripts used to generate the results are available upon request.

\bibliographystyle{naturemag}
\bibliography{scopus}

@article{plapp2011unified,
  title={Unified derivation of phase-field models for alloy solidification from a grand-potential functional},
  author={Plapp, Mathis},
  journal={Phys. Rev. E},
  volume={84},
  number={3},
  pages={031601},
  year={2011},
  publisher={APS}
}

@article{gaston2009moose,
  title={{MOOSE}: A parallel computational framework for coupled systems of nonlinear equations},
  author={Gaston, Derek and Newman, Chris and Hansen, Glen and Lebrun-Grandie, Damien},
  journal={Nucl. Eng. Des.},
  volume={239},
  number={10},
  pages={1768--1778},
  year={2009},
  publisher={Elsevier}
}

@article{olson2009materials,
  title={Materials corrosion in molten {LiF}--{NaF}--{KF} salt},
  author={Olson, Luke C and Ambrosek, James W and Sridharan, Kumar and Anderson, Mark H and Allen, Todd R},
  journal={J. Fluor. Chem.},
  volume={130},
  number={1},
  pages={67--73},
  year={2009},
  publisher={Elsevier}
}

@techreport{manly1957aircraft,
  title={Aircraft Reactor Experiment--Metallurgical Aspects},
  author={Manly, W. D. and Adamson Jr, G. M. and Coobs, J. H. and DeVan, J. H. and Douglas, D. A. and Hoffman, E. E. and Patriarca, P},
  year={1957},
  institution={Oak Ridge National Lab., Tenn.}
}

@article{kelleher2022thermal,
  title={Thermal gradient mass transport corrosion in {NaCl}-{MgCl2} and {MgCl2}-{NaCl}-{KCl} molten salts},
  author={Kelleher, Brian C and Gagnon, Sean F and Mitchell, Ivan G},
  journal={Mater. Today Commun.},
  volume={33},
  pages={104358},
  year={2022},
  publisher={Elsevier}
}

@article{raiman2018aggregation,
  title={Aggregation and data analysis of corrosion studies in molten chloride and fluoride salts},
  author={Raiman, Stephen S and Lee, Sangkeun},
  journal={J. Nucl. Mater.},
  volume={511},
  pages={523--535},
  year={2018},
  publisher={Elsevier}
}

@incollection{sridharan2013corrosion,
  title={Corrosion in molten salts},
  author={Sridharan, K and Allen, T. R.},
  booktitle={Molten salts chemistry},
  pages={241--267},
  year={2013},
  publisher={Elsevier}
}

@article{bhave2023electrochemical,
  title={An electrochemical mesoscale tool for modeling the corrosion of structural alloys by molten salt},
  author={Bhave, Chaitanya Vivek and Zheng, Guiqiu and Sridharan, Kumar and Schwen, Daniel and Tonks, Michael R},
  journal={J. Nucl. Mater.},
  volume={574},
  pages={154147},
  year={2023},
  publisher={Elsevier}
}

@article{baes1974chemistry,
  title={The chemistry and thermodynamics of molten salt reactor fuels},
  author={Baes Jr, C. F.},
  journal={J. Nucl. Mater.},
  volume={51},
  number={1},
  pages={149--162},
  year={1974},
  publisher={Elsevier}
}

@article{zheng2018corrosion,
  title={Corrosion of Structural Alloys in High-Temperature Molten Fluoride Salts for Applications in Molten Salt Reactors: Zheng and Sridharan},
  author={Zheng, Guiqiu and Sridharan, Kumar},
  journal={JOM},
  volume={70},
  number={8},
  pages={1535--1541},
  year={2018},
  publisher={Springer}
}

@article{ouyang2013effect,
  title={Effect of moisture on corrosion of {Ni}-based alloys in molten alkali fluoride {FLiNaK} salt environments},
  author={Ouyang, Fan-Yi and Chang, Chi-Hung and You, Bo-Chien and Yeh, Tsung-Kuang and Kai, Ji-Jung},
  journal={J. Nucl. Mater.},
  volume={437},
  number={1-3},
  pages={201--207},
  year={2013},
  publisher={Elsevier}
}

@inproceedings{ding2019molten,
  title={Molten chloride salts for next generation {CSP} plants: Selection of promising chloride salts \& study on corrosion of alloys in molten chloride salts},
  author={Ding, Wenjin and Bonk, Alexander and Bauer, Thomas},
  booktitle={AIP Conf. Proc.},
  volume={2126},
  number={1},
  pages={200014},
  year={2019},
  organization={AIP Publishing LLC}
}

@article{okonkwo2024corrosion,
  title={Corrosion behaviour of {Al}-containing alloys in Cl-based molten salt environment},
  author={Okonkwo, Bright O and Kim, Chaewon and An, Taejeong and Jang, Changheui and Kang, Dokyu and Yang, Wonseok and Choi, Sungyeol},
  journal={J. Nucl. Mater.},
  volume={599},
  pages={155207},
  year={2024},
  publisher={Elsevier}
}

@article{hao2025corrosion,
  title={Corrosion behavior of {Ni}-based alloys in {NaCl}-{KCl}-{MgCl2} molten salts based on cellular automata simulation},
  author={Hao, S and Wang, S. Q. and Ye, H and Xin, X and Tao, Y. B.},
  journal={Sol. Energy Mater. Sol. Cells},
  volume={283},
  pages={113449},
  year={2025},
  publisher={Elsevier}
}

@article{ding2021progress,
  title={Progress in research and development of molten chloride salt technology for next generation concentrated solar power plants},
  author={Ding, Wenjin and Bauer, Thomas},
  journal={Engineering},
  volume={7},
  number={3},
  pages={334--347},
  year={2021},
  publisher={Elsevier}
}

@article{lei2024corrosion,
  title={Corrosion behavior of {Ni}-{Cr} alloys with different {Cr} contents in {NaCl}-{KCl}-{MgCl2}},
  author={Lei, Peng and Zhou, Lizhen and Zhang, Yu and Wang, Fuli and Li, Qinzhe and Liu, Jiangyan and Xiang, Xueyun and Wu, Hang and Wang, Wen and Wang, Fuhui},
  journal={Materials},
  volume={17},
  number={10},
  pages={2335},
  year={2024},
  publisher={MDPI}
}

@article{roper2022molten,
  title={Molten salt for advanced energy applications: A review},
  author={Roper, Robin and Harkema, Megan and Sabharwall, Piyush and Riddle, Catherine and Chisholm, Brandon and Day, Brandon and Marotta, Paul},
  journal={Ann. Nucl. Energy},
  volume={169},
  pages={108924},
  year={2022},
  publisher={Elsevier}
}

@misc{standard_redox_table,
  author       = {{LibreTexts Chemistry}},
  title        = {Standard Reduction Potentials by Element},
  year         = {2025},
  url          = {https://chem.libretexts.org/Ancillary_Materials/Reference/Reference_Tables/Electrochemistry_Tables/P1%3A_Standard_Reduction_Potentials_by_Element},
  note         = {Accessed: 2026-06-19}
}

@article{aagesen2018grand,
  title={Grand-potential-based phase-field model for multiple phases, grains, and chemical components},
  author={Aagesen, Larry K and Gao, Yipeng and Schwen, Daniel and Ahmed, Karim},
  journal={Phys. Rev. E},
  volume={98},
  number={2},
  pages={023309},
  year={2018},
  publisher={APS}
}

@article{choudhury2015method,
  title={A method for coupling the phase-field model based on a grand-potential formalism to thermodynamic databases},
  author={Choudhury, Abhik and Kellner, Michael and Nestler, Britta},
  journal={Curr. Opin. Solid State Mater. Sci.},
  volume={19},
  number={5},
  pages={287--300},
  year={2015},
  publisher={Elsevier}
}

@article{chatterjee2021grand,
  title={A grand-potential based phase-field approach for simulating growth of intermetallic phases in multicomponent alloy systems},
  author={Chatterjee, Sourav and Moelans, Nele},
  journal={Acta Mater.},
  volume={206},
  pages={116630},
  year={2021},
  publisher={Elsevier}
}

@article{zhang2025nonequilibrium,
  title={Nonequilibrium thermodynamic foundation of the grand-potential phase field model},
  author={Zhang, Jin and Warren, James A and Voorhees, Peter W},
  journal={Phys. Rev. E},
  volume={111},
  number={2},
  pages={L022104},
  year={2025},
  publisher={APS}
}

@article{kubendran2020grand,
  title={Grand-potential based phase-field model for systems with interstitial sites},
  author={Kubendran Amos, P. G. and Nestler, Britta},
  journal={Sci. Rep.},
  volume={10},
  number={1},
  pages={22423},
  year={2020},
  publisher={Nature Publishing Group UK London}
}

@article{biswas2022solidification,
  title={Solidification and grain formation in alloys: a 2d application of the grand-potential-based phase-field approach},
  author={Biswas, Sudipta and Liu, Dehao and Aagesen, Larry K and Jiang, Wen},
  journal={Model. Simul. Mater. Sci. Eng.},
  volume={30},
  number={2},
  pages={025013},
  year={2022},
  publisher={IOP Publishing}
}

@article{guyer2004phase,
  title={Phase field modeling of electrochemistry. II. Kinetics},
  author={Guyer, Jonathan E and Boettinger, William J and Warren, James A and McFadden, Geoffrey B},
  journal={Phys. Rev. E},
  volume={69},
  number={2},
  pages={021604},
  year={2004},
  publisher={APS}
}

@article{cogswell2015quantitative,
  title={Quantitative phase-field modeling of dendritic electrodeposition},
  author={Cogswell, Daniel A},
  journal={Phys. Rev. E},
  volume={92},
  number={1},
  pages={011301},
  year={2015},
  publisher={APS}
}

@article{knoll2004jacobian,
  title={Jacobian-free Newton--Krylov methods: a survey of approaches and applications},
  author={Knoll, Dana A and Keyes, David E},
  journal={J. Comput. Phys.},
  volume={193},
  number={2},
  pages={357--397},
  year={2004},
  publisher={Elsevier}
}

@article{pernice2001multigrid,
  title={A multigrid-preconditioned Newton--Krylov method for the incompressible Navier--Stokes equations},
  author={Pernice, Michael and Tocci, Michael D},
  journal={SIAM J. Sci. Comput.},
  volume={23},
  number={2},
  pages={398--418},
  year={2001},
  publisher={SIAM}
}

@article{mavriplis2002assessment,
  title={An assessment of linear versus nonlinear multigrid methods for unstructured mesh solvers},
  author={Mavriplis, Dimitri J},
  journal={J. Comput. Phys.},
  volume={175},
  number={1},
  pages={302--325},
  year={2002},
  publisher={Elsevier}
}

@article{ronne2020revealing,
  title={Revealing {3D} morphological and chemical evolution mechanisms of metals in molten salt by multimodal microscopy},
  author={Ronne, Arthur and He, Lingfeng and Dolzhnikov, Dmitriy and Xie, Yi and Ge, Mingyuan and Halstenberg, Phillip and Wang, Yachun and Manard, Benjamin T and Xiao, Xianghui and Lee, Wah-Keat and others},
  journal={ACS Appl. Mater. Interfaces},
  volume={12},
  number={15},
  pages={17321--17333},
  year={2020},
  publisher={ACS Publications}
}

@article{liu2023temperature,
  title={Temperature-dependent morphological evolution during corrosion of the {Ni}-20Cr alloy in molten salt revealed by multiscale imaging},
  author={Liu, Xiaoyang and Bawane, Kaustubh and Zheng, Xiaoyin and Ge, Mingyuan and Halstenberg, Phillip and Maltsev, Dmitry S and Ivanov, Alexander S and Dai, Sheng and Xiao, Xianghui and Lee, Wah-Keat and others},
  journal={ACS Appl. Mater. Interfaces},
  volume={15},
  number={10},
  pages={13772--13782},
  year={2023},
  publisher={ACS Publications}
}

@article{feng2022grain,
  title={Grain size effect on corrosion behavior of Inconel 625 film against molten {MgCl2}-{NaCl}-{KCl} salt},
  author={Feng, Jinghua and Mao, Li and Yuan, Guangcui and Zhao, Youyang and Vidal, Judith and Liu, Li Emily},
  journal={Corros. Sci.},
  volume={197},
  pages={110097},
  year={2022},
  publisher={Elsevier}
}

@article{copeland2022assessing,
  title={Assessing the interfacial corrosion mechanism of Inconel 617 in chloride molten salt corrosion using multi-modal advanced characterization techniques},
  author={Copeland-Johnson, Trishelle M and Murray, Daniel J and Cao, Guoping and He, Lingfeng},
  journal={Front. Nucl. Eng.},
  volume={1},
  pages={1049693},
  year={2022},
  publisher={Frontiers Media SA}
}

@article{liu2024elucidating,
  title={Elucidating the transition of {3D} morphological evolution of binary alloys in molten salts with metal ion additives},
  author={Liu, Xiaoyang and Bawane, Kaustubh K and Clark, Charles and Peng, Yuxiang and Woods, Michael E and Halstenberg, Phillip and Xiao, Xianghui and Lee, Wah-Keat and Ma, Lu and Ehrlich, Steven and others},
  journal={ACS Appl. Mater. Interfaces},
  volume={16},
  number={34},
  pages={45606--45618},
  year={2024},
  publisher={ACS Publications}
}

@article{wang2017corrosion,
  title={Corrosion behavior of nickel-based superalloys in thermal storage medium of molten eutectic {NaCl}-{MgCl2} in atmosphere},
  author={Wang, Jun-wei and Zhang, Cui-zhen and Li, Zhuo-hua and Zhou, Hong-xia and He, Jia-xin and Yu, Jing-chao},
  journal={Sol. Energy Mater. Sol. Cells},
  volume={164},
  pages={146--155},
  year={2017},
  publisher={Elsevier}
}

@article{moelans2008introduction,
  title={An introduction to phase-field modeling of microstructure evolution},
  author={Moelans, Nele and Blanpain, Bart and Wollants, Patrick},
  journal={Calphad},
  volume={32},
  number={2},
  pages={268--294},
  year={2008},
  publisher={Elsevier}
}

@article{ravash2017three,
  title={Three-dimensional phase-field simulation of microstructural evolution in three-phase materials with different interfacial energies and different diffusivities},
  author={Ravash, Hamed and Vleugels, Jef and Moelans, Nele},
  journal={J. Mater. Sci.},
  volume={52},
  number={24},
  pages={13852--13867},
  year={2017},
  publisher={Springer}
}

@article{d2021impurity,
  title={Impurity driven corrosion behavior of {HAYNES}{\textregistered} 230{\textregistered} alloy in molten chloride Salt},
  author={D’Souza, Brendan and Zhuo, Weiqian and Yang, Qiufeng and Leong, Amanda and Zhang, Jinsuo},
  journal={Corros. Sci.},
  volume={187},
  pages={109483},
  year={2021},
  publisher={Elsevier}
}

@article{mortazavi2022high,
  title={High-temperature corrosion of a nickel-based alloy in a molten chloride environment--The effect of thermal and chemical purifications},
  author={Mortazavi, Anna and Zhao, Youyang and Esmaily, Mohsen and Allanore, Antoine and Vidal, Judith and Birbilis, Nick},
  journal={Sol. Energy Mater. Sol. Cells},
  volume={236},
  pages={111542},
  year={2022},
  publisher={Elsevier}
}

@article{mills2025uncovering,
  title={Uncovering the re-distribution mechanism of {Ni} in a de-alloyed {Ni}-{Cr} alloy in molten fluorinated salts},
  author={Mills, Sean H and Chan, Ho Lun and Bieberdorf, Nathan and Romanovskaia, Elena and Romanovski, Valentin and Tran, Minh H and Capolungo, Laurent and Asta, Mark and Scully, John R and Minor, Andrew M and others},
  journal={npj Mater. Degrad.},
  volume={9},
  number={1},
  pages={87},
  year={2025},
  publisher={Nature Publishing Group UK London}
}

@article{hendrix2025understanding,
  title={Understanding coarsening of a post-corrosion microstructure in a molten salt by combining phase-field modeling and in situ tomography},
  author={Hendrix, Ellery J and Andrews, W Beck and Liu, Xiaoyang and Chen-Wiegart, Yu-chen Karen and Thornton, Katsuyo},
  journal={Acta Mater.},
  volume={297},
  pages={121299},
  year={2025},
  publisher={Elsevier}
}

@article{dinsdale1991sgte,
  title={{SGTE} data for pure elements},
  author={Dinsdale, Alan T},
  journal={Calphad},
  volume={15},
  number={4},
  pages={317--425},
  year={1991},
  publisher={Elsevier}
}

@article{gong2018temperature,
  title={Temperature dependence of the Gibbs energy of vacancy formation of fcc {Ni}},
  author={Gong, Yilun and Grabowski, Blazej and Glensk, Albert and K{\"o}rmann, Fritz and Neugebauer, J{\"o}rg and Reed, Roger C},
  journal={Phys. Rev. B},
  volume={97},
  number={21},
  pages={214106},
  year={2018},
  publisher={APS}
}

@article{bhave_effect_2025,
    title = {The effect of nickel coatings on corrosion of nickel-chrome alloys in molten {FLiBe} determined using a phase-field model},
    volume = {606},
    issn = {0022-3115},
    doi = {10.1016/j.jnucmat.2025.155616},
    urldate = {2025-01-20},
    journal = {J. Nucl. Mater.},
    author = {Bhave, Chaitanya and Tonks, Michael R.},
    month = feb,
    year = {2025},
    pages = {155616},
}

@article{evered_synergistic_2026,
    title = {Synergistic effects of irradiation and molten salt corrosion influenced by grain boundary types and crystallographic orientation},
    volume = {258},
    issn = {0010-938X},
    doi = {10.1016/j.corsci.2025.113385},
    urldate = {2025-10-27},
    journal = {Corros. Sci.},
    author = {Evered, Cole and Falconer, Cody and Liu, Junliang and Tonks, Michael R. and Sridharan, Kumar and Couet, Adrien},
    month = jan,
    year = {2026},
    pages = {113385},
}

@article{muransky2019molten,
  title={Molten salt corrosion of {Ni}-Mo-{Cr} candidate structural materials for Molten Salt Reactor ({MSR}) systems},
  author={Mur{\'a}nsky, O and Yang, C and Zhu, H and Karatchevtseva, I and Sl{\'a}ma, P and Nov{\`y}, Z and Edwards, L},
  journal={Corros. Sci.},
  volume={159},
  pages={108087},
  year={2019},
  publisher={Elsevier}
}

@article{wang2016effect,
  title={Effect of grain refinement on the corrosion of {Ni}-{Cr} alloys in molten (Li, Na, K) F},
  author={Wang, Yan Li and Wang, Qian and Liu, Hui Jun and Zeng, Chao Liu},
  journal={Corros. Sci.},
  volume={109},
  pages={43--49},
  year={2016},
  publisher={Elsevier}
}

@article{wazzan1965lattice,
  title={Lattice and grain boundary self-diffusion in nickel},
  author={Wazzan, Ahmed Rassem},
  journal={J. Appl. Phys.},
  volume={36},
  number={11},
  pages={3596--3599},
  year={1965},
  publisher={American Institute of Physics}
}

@article{chen2003volume,
  title={Volume and grain boundary diffusion of chromium in {Ni}-base {Ni}-{Cr}-{Fe} alloys},
  author={Chen, Tien-Fu and Tiwari, Gyanendra Prasad and Iijima, Yoshiaki and Yamauchi, Kiyoshi},
  journal={Mater. Trans.},
  volume={44},
  number={1},
  pages={40--46},
  year={2003},
  publisher={The Japan Institute of Metals and Materials}
}

@article{smith2022structure,
  title={Structure-property relationships in actinide containing molten salts--A review: Understanding and modelling the chemistry of nuclear fuel salts},
  author={Smith, A. L.},
  journal={J. Mol. Liq.},
  volume={360},
  pages={119426},
  year={2022},
  publisher={Elsevier}
}

@article{zohuri2020heat,
  title={Heat-pipe heat exchangers for salt-cooled fission and fusion reactors to avoid salt freezing and control tritium: a review},
  author={Zohuri, Bahman and Lam, Stephen and Forsberg, Charles},
  journal={Nucl. Technol.},
  volume={206},
  number={11},
  pages={1642--1658},
  year={2020},
  publisher={Taylor \& Francis}
}

@article{tiesinga2021codata,
  title={{CODATA} recommended values of the fundamental physical constants: 2018},
  author={Tiesinga, Eite and Mohr, Peter J and Newell, David B and Taylor, Barry N},
  journal={J. Phys. Chem. Ref. Data},
  volume={50},
  number={3},
  pages={033105},
  year={2021},
  publisher={AIP Publishing LLC for the National Institute of Standards and Technology}
}

@phdthesis{zheng2015corrosion,
  title={Corrosion behavior of alloys in molten fluoride salts},
  author={Zheng, Guiqiu},
  year={2015},
  school={The University of Wisconsin-Madison}
}

@article{wu2017exchange,
  title={Exchange current densities and charge-transfer coefficients of chromium and iron dissolution in molten {LiF}-{NaF}-{KF} Eutectic},
  author={Wu, Wei and Guo, Shaoqiang and Zhang, Jinsuo},
  journal={J. Electrochem. Soc.},
  volume={164},
  number={13},
  pages={C840--C844},
  year={2017},
  publisher={The Electrochemical Society}
}

@article{haremski2021thermal,
  title={A thermal grooving study of relative grain boundary energies of nickel in polycrystalline {Ni} and in a {Ni}/{YSZ} anode measured by atomic force microscopy},
  author={Haremski, Patricia and Epple, Lars and Wieler, Matthias and Lupetin, Piero and Thelen, Richard and Hoffmann, Michael J},
  journal={Acta Mater.},
  volume={214},
  pages={116936},
  year={2021},
  publisher={Elsevier}
}

@book{serway1999college,
  title={College physics},
  author={Serway, Raymond A and Faughn, Jerry S},
  year={1999},
  publisher={Pearson Educaci{\'o}n}
}

\section{Acknowledgments}
This work was supported by the U.S. Department of Energy, Office of Nuclear Energy, through the Nuclear Energy University Program under Project No.~23-29182. The authors also acknowledge University of Florida Research Computing for providing computational resources and support.

\section*{Author Contributions}
\textbf{Thompson O. Igunma:} Conceptualization, Methodology, Investigation, Software, Visualization, Formal analysis, Validation, Data curation, Writing - original draft, Writing - review \& editing.
\textbf{Soumya Bandyopadhyay:}  Conceptualization, Methodology, Software, Visualization, Formal analysis, Validation, Data curation, Writing - review \& editing.
\textbf{Avi Porter:} Methodology, Formal analysis.
\textbf{Chaitanya V. Bhave:} Software.
\textbf{Yongfeng Zhang:} Experimental collaboration and research support.
\textbf{Vishal Yadav:} Conceptualization, Supervision, Formal analysis, Editing.
\textbf{Michael R. Tonks:} Conceptualization, Supervision, Project administration, Resources, Writing - review $\&$ editing, Funding acquisition.

\section*{Declaration of Competing Interest}
The authors declare that they have no known competing financial interests or personal relationships that could have appeared to influence the work reported in this article.

\section*{Additional Information}

\noindent\textbf{Correspondence} and requests for materials should be addressed to Michael R. Tonks.
\end{document}